\documentclass[11pt,a4paper]{article}
\usepackage{jheppub}
\usepackage[T1]{fontenc}
\usepackage{lineno}
\usepackage{graphicx}
\usepackage{amsmath,amssymb}
\usepackage{mathrsfs}
\usepackage{array}
\usepackage{orcidlink}

\usepackage{fontawesome5}

\usepackage{indentfirst}

\newcommand{\dd}{\mathrm{d}}
\newcommand{\ii}{\mathrm{i}}

\preprint{KA-TP-40-2026, P3H-26-104}

\title{Simplicity of correlators in inflationary models}

\author{Yang Li$^a$\,\orcidlink{0000-0002-5497-2839}}
\author{Yingxuan Xu$^b$\,\orcidlink{0000-0001-6135-8864}}
\affiliation[a]{Department of Physics, Technion -- Israel Institute of Technology, Haifa 3200003, Israel}
\affiliation[b]{Institute for Theoretical Physics, KIT, Wolfgang-Gaede-Straße 1, 76131 Karlsruhe, Germany}

\emailAdd{leey0342@gmail.com}
\emailAdd{yingxuan.xu@kit.edu}

\abstract{
Equal-time cosmological correlators can be analytically simpler than the wavefunction coefficients from which they are constructed. We investigate how this simplicity changes once inflationary time dependence is included. In the conformally coupled cubic triangle, sixteen of the twenty-eight wavefunction symbol letters are absent from the correlator. Nine require propagator combinations that cannot occur in the in--in contour, while the other seven cancel between time-reflected branches. Time-dependent interaction profiles break the reflection cancellation and restore the seven cancelled letters at first order, leaving the other nine absent. When the internal mode function also evolves, the contour restriction is lifted and all sixteen letters return at first order. The same contour assembly also delays letters created only by mode corrections. In a parity-odd Goldstone five-point exchange, selected folded letters enter the wavefunction at second and third order in the deformation parameters, appear one order later in the correlator, and vanish to all finite orders for a compensated profile. At finite deformation parameters, the correlator can exclude selected relative periods of fixed Fermat elliptic curves, K3 surfaces, and Calabi--Yau threefolds, as well as inhomogeneous elliptic contribution, while retaining other periods of the same geometry.
}


\begin{document}
\emergencystretch=1.5em

\addtocontents{toc}{\protect\enlargethispage{2\baselineskip}}
\maketitle
\raggedbottom

\newpage

\section{Introduction}

Inflation converts primordial quantum fluctuations into the initial conditions for cosmological structure \cite{Starobinsky:1980te,Guth:1980zm,Linde:1981mu,Albrecht:1982wi,Mukhanov:1981xt,Hawking:1982cz,Starobinsky:1982ee,Guth:1982ec,Bardeen:1983qw}. While the power spectrum records their leading Gaussian statistics, higher-point equal-time correlators probe primordial interactions and additional fields coupled to the inflaton \cite{Maldacena:2002vr,Seery:2005wm,Chen:2006nt,Cheung:2007st,Chen:2009zp,Arkani-Hamed:2015bza,Aoki:2026smw}. These correlators can be computed directly on the in--in contour or assembled from the squared late-time wavefunction \cite{Schwinger:1960qe,Keldysh:1964ud,Weinberg:2005vy,Donath:2024utn,Chowdhury:2025ohm,Grafe:2026dqn}.

At first sight, equal-time correlators might be expected to be more complicated than wavefunction coefficients, since the Born rule builds them from sums of products of wavefunction coefficients. Recent studies in exact de Sitter space reveal the opposite pattern \cite{Arkani-Hamed:2017fdk,Goodhew:2021oqg,Melville:2021lst,Glew:2025arc,Arkani-Hamed:2025mce,Su:2026jhc}. Polylogarithmic observables are organized by irreducible energy combinations in their logarithmic differentials, called symbol letters \cite{Hillman:2019wgh,Arkani-Hamed:2023kig,He:2024olr}. In this sense, correlators can contain far fewer letters than the corresponding wavefunctions. In conformally coupled cubic theory, for example, the triangle wavefunction contains twenty-eight symbol letters, whereas the correlator contains only twelve \cite{Chowdhury:2026dwm}. Related simplifications appear in one-loop correlators in flat and de Sitter space \cite{Pimentel:2026oneloop,Henn:2026triangle}, and persist for massive loops beyond conformal coupling, where elliptic structures present at intermediate stages cancel from the final correlator \cite{Ahmed:2026massive}. This mirrors a broader pattern in scattering amplitudes and form factors, where physical observables prove far simpler than their intermediate representations \cite{He:2026formfactor,Fang:2026ABJM,Bautista:2026classical}.

Why do these sixteen letters disappear, and how much of this simplicity survives during inflation? Examining the conformal triangle shows that the sixteen absences do not share a single origin. Nine require combinations of direct and image propagator terms that cannot arise from any assignment of vertices to the two branches of the in--in contour. The other seven do arise from allowed branch assignments, but cancel when the two time-reflected halves of the contour are summed. Because these two mechanisms rely on different features of the conformal theory, inflationary time evolution need not break them at the same stage.

Testing this behavior across inflationary models faces a practical obstacle. When different interaction profiles and mode functions are integrated directly into separate special functions, it becomes difficult to see whether a missing letter had no physical source or cancelled between allowed terms. To keep these effects transparent, we reduce all time-ordered integrals to a single family of standard seed integrals using integration-by-parts and normalized GKZ relations \cite{Gelfand:1990bua,delaCruz:2019skx,Klausen:2019hrg,Grimm:2024tbg,Grimm:2025zhv}. The seeds obey an exact $\dd\log$ differential equation that determines both their perturbative symbols and their finite-parameter differential systems. Keeping the contour weights and physical momentum relations explicit outside the seeds allows us to follow every analytic structure from individual ordered terms into the complete observable.

We apply this approach first to one-loop spectator correlators at fixed spatial loop momentum \cite{Cheung:2007st,Chen:2009zp}. In a mixed clock--spectator model, time-dependent interaction profiles leave the conformal propagators unchanged. They break the time-reflection cancellation and restore the seven cancelled triangle letters at first order, while the nine contour-excluded letters remain absent to every finite order. In a rolling-spectator model, the evolving kinetic normalization modifies the internal propagator itself. At first order in the rolling parameter, the propagator develops an image-like term on a single branch, lifting the contour restriction and restoring all sixteen missing letters simultaneously.

A natural follow-up question arises when a letter does not exist in the undeformed wavefunction at all, and is created only by inflationary mode corrections. Does it enter the wavefunction and the correlator at the same order? We examine this in a parity-odd Goldstone five-point exchange \cite{Cheung:2007st,Cabass:2022rhr}. Selected folded letters first enter the wavefunction at second and third order in the deformation parameters. Because the connected parity-odd coefficient enters the correlator multiplied by the sine of a contour phase, these letters are delayed by one order in the correlator, appearing only at third and fourth order. When the cubic coupling profile compensates the evolving kinetic term, the contour phase vanishes identically and these letters remain absent from the correlator at every finite order.

Finally, we keep the deformation parameters finite. The time integrals then need not remain polylogarithmic, and symbol letters no longer capture their full analytic content. At rational twists, the same seed integrals instead represent algebraic periods \cite{Bloch:2013tra,Broedel:2017kkb,Bourjaily:2018ycu}. We test whether selected wavefunction contributions can be reconstructed algebraically from the correlator functions and their derivatives. The spectator bubble retains both its elliptic and genus-two periods. In complete sums of triangle, box, and pentagon correlators, however, vanishing contour phases exclude selected relative periods of fixed Fermat elliptic curves, K3 surfaces, and Calabi--Yau threefolds while retaining other periods of the same varieties. In the Goldstone exchange at finite parameters, the unbalanced correlator retains ordinary elliptic periods through its factorized cuts, but cannot reconstruct an additional inhomogeneous elliptic contribution present in the wavefunction.

The paper is organized as follows. In Section~\ref{sec:cisf-and-beyond}, we review the in--in and wavefunctional descriptions and separate the two mechanisms behind the missing letters of the conformal triangle. In Section~\ref{sec:interactions-to-symbols}, we derive the reduction to ordered seed integrals and their exact $\dd\log$ differential equation, and apply them to the conformal triangle. In Section~\ref{sec:inflationary-models}, we track the restoration and delay of symbol letters in the spectator and Goldstone models. In Section~\ref{sec:exact-parameters}, we keep the deformation parameters finite and analyze the survival and exclusion of algebraic periods. We summarize our conclusions and discuss future extensions in Section~\ref{sec:conclusion}. Technical derivations and explicit noncancellation proofs are collected in the appendices.

\section{Wavefunctions, cuts and conformally coupled theory}
\label{sec:cisf-and-beyond}

\subsection{Equal-time correlators and the wavefunction}
\label{sec:cosmological-correlators}

Throughout this work we compare late-time wavefunction coefficients with equal-time correlators built from the same interactions. For a real scalar field $\varphi$ on the spatially flat FLRW spacetime
\begin{equation}
 \dd s^2 = a^2(\eta)\left(-\dd\eta^2 + \dd\mathbf{x}^2\right),
\end{equation}
spatial translation invariance defines the primed connected $n$-point correlator $\mathcal{C}_n$ through
\begin{equation}
 \bigl\langle
 \varphi_{\mathbf{k}_1}(\eta_*)\cdots
 \varphi_{\mathbf{k}_n}(\eta_*)
 \bigr\rangle_c
 =
 (2\pi)^3\delta^{(3)}
 \!\left(\sum_{a=1}^n\mathbf{k}_a\right)
 \mathcal{C}_n(\mathbf{k}_1,\ldots,\mathbf{k}_n;\eta_*).
 \label{eq:primed-correlator}
\end{equation}

In the in--in formalism, the expectation value at observation time $\eta_*$ evolves forward and backward along a closed time contour \cite{Schwinger:1960qe,Keldysh:1964ud,Jordan:1986ug,Weinberg:2005vy},
\begin{equation}
 \begin{aligned}
 \langle\mathcal{O}(\eta_*)\rangle
 =\biggl\langle0\biggl|&
 \overline{T}\exp\!\left(
 \ii\int_{\eta_0}^{\eta_*}
 \dd\eta\,H_{\mathrm{int}}(\eta)\right)
 \mathcal{O}_I(\eta_*)\\
 &\times
 T\exp\!\left(
 -\ii\int_{\eta_0}^{\eta_*}
 \dd\eta\,H_{\mathrm{int}}(\eta)\right)
 \biggr|0\biggr\rangle,
 \end{aligned}
 \label{eq:in-in-definition}
\end{equation}
with conjugate vacuum prescriptions at the past endpoints. Each interaction vertex therefore lies on one of two branches, labeled by $\sigma=\pm$, and a correlator sums over all branch assignments with their corresponding propagators and branch weights.

This branch sum simplifies after rotating to Euclidean time. Writing
\begin{equation}
 \eta = \eta_* + \ii\sigma\tau,
 \qquad
 t = \sigma\tau,
 \qquad
 \tau > 0,
\end{equation}
glues the two half-lines into the full real $t$ axis. On this axis, the simultaneous reflection $t_v \mapsto -t_v$ exchanges the two branches of every vertex.

The same equal-time correlator can alternatively be expressed through the late-time wavefunctional \cite{Hartle:1983ai,Maldacena:2002vr,Maldacena:2011nz},
\begin{equation}
 \Psi_{\eta_*}[\bar\varphi]
 =
 \mathcal{N}\exp\!\left[
 -\sum_{n\ge1}\frac{1}{n!}
 \int_{\mathbf{k}_1}\cdots\int_{\mathbf{k}_n}
 (2\pi)^3\delta^{(3)}
 \!\left(\sum_a\mathbf{k}_a\right)
 \psi_n
 \prod_{a=1}^n\bar\varphi_{-\mathbf{k}_a}
 \right].
 \label{eq:wavefunction-expansion}
\end{equation}
Defining
\begin{equation}
 W_n = -\psi_n,
 \qquad
 \mathcal{R}_n(\mathbf{k})
 =
 W_n(\mathbf{k}) + W_n^*(-\mathbf{k}),
 \label{eq:W-Born-vertices}
\end{equation}
the equal-time correlator follows from the Born rule,
\begin{equation}
 \langle\mathcal{O}[\bar\varphi]\rangle_{\eta_*}
 =
 \frac{
 \int\mathcal{D}\bar\varphi\,
 |\Psi_{\eta_*}[\bar\varphi]|^2
 \mathcal{O}[\bar\varphi]
 }{
 \int\mathcal{D}\bar\varphi\,
 |\Psi_{\eta_*}[\bar\varphi]|^2
 }.
 \label{eq:born-rule}
\end{equation}
Expanding the functional integral shows that an $n$-point correlator combines the $n$-point combination $\mathcal{R}_n$ with products of lower-point wavefunction coefficients, schematically $\mathcal{C}_4 \sim \mathcal{R}_4 + \mathcal{R}_3 P \mathcal{R}_3$. Analytic structures present in individual wavefunction coefficients can therefore cancel either between the two conjugate terms inside $\mathcal{R}_n$ or against the factorized lower-point products \cite{Maldacena:2011nz,Chowdhury:2025ohm}. For parity-odd coefficients, for instance, combining $W_n(\mathbf{k})$ with $W_n^*(-\mathbf{k})$ turns an overall continuation phase into a sine. To see how both contour restrictions and cancellations operate concretely, we turn to conformally coupled cubic theory.

\subsection{Conformally coupled cubic theory and graph cuts}
\label{sec:cc-case-study}
\label{sec:cisf}

Conformally coupled $\varphi^3$ theory in four-dimensional de Sitter space provides the simplest setting in which wavefunction and correlator alphabets differ \cite{Arkani-Hamed:2017fdk,Hillman:2019wgh,Arkani-Hamed:2023kig,Chowdhury:2023arc,Chowdhury:2025ohm,Chowdhury:2026dwm}. Its action is
\begin{equation}
 S = -\int\dd^4x\sqrt{-g}\left[
 \frac{1}{2}g^{\mu\nu}\partial_\mu\varphi\partial_\nu\varphi
 +\frac{R}{12}\varphi^2 + \frac{\lambda}{3!}\varphi^3\right],
 \qquad
 a(\eta) = -\frac{1}{H\eta},
 \quad \eta < 0,
 \label{eq:cc-cubic-action}
\end{equation}
with $R=12H^2$. Rescaling the field to $\chi = a\varphi$ removes the curvature coupling and brings the action, up to a boundary term, to
\begin{equation}
 S = \int\dd\eta\,\dd^3x\left[
 \frac{1}{2}(\chi')^2 - \frac{1}{2}(\boldsymbol{\nabla}\chi)^2
 - \frac{\lambda a(\eta)}{3!}\chi^3\right].
 \label{eq:cc-cubic-rescaled-action}
\end{equation}
The free modes of $\chi$ are flat-space plane waves, while $a(\eta)\propto 1/\eta$ supplies a logarithmic measure $\dd\tau_v/\tau_v$ at every Euclidean interaction vertex.

Consider a connected graph $G=(V,E)$, where $x_v$ is the sum of external energy magnitudes entering vertex $v$ and $y_e$ is the energy on internal edge $e=(uv)$. In positive Euclidean times $\tau_v>0$, each conformal internal propagator decomposes into a direct exponential $D_e$ and an image exponential $R_e$,
\begin{equation}
 D_e(\tau_u,\tau_v) = \frac{\mathrm{e}^{-y_e|\tau_u-\tau_v|}}{2y_e},
 \qquad
 R_e(\tau_u,\tau_v) = \frac{\mathrm{e}^{-y_e(\tau_u+\tau_v)}}{2y_e},
 \qquad
 G_{\Psi,e} = D_e - R_e.
 \label{eq:cisf-direct-image}
\end{equation}
The image piece $R_e$ enforces the Dirichlet boundary condition at $\eta_*=0$ in the wavefunction. Suppressing couplings, external factors, and common propagator normalizations, a wavefunction graph therefore takes the form
\begin{equation}
 \mathcal{I}^W_G
 =
 \int_{(0,\infty)^{|V|}}
 \prod_{v\in V}
 \frac{\dd\tau_v}{\tau_v}\mathrm{e}^{-x_v\tau_v}
 \prod_{e=(uv)\in E}
 \left[
 \mathrm{e}^{-y_e|\tau_u-\tau_v|}
 -
 \mathrm{e}^{-y_e(\tau_u+\tau_v)}
 \right].
 \label{eq:cc-cubic-wave-integral}
\end{equation}
Expanding the product of propagators over all edges gives
\begin{equation}
 \prod_{e\in E}(D_e - R_e)
 =
 \sum_{I\subseteq E}(-1)^{|I|}
 \prod_{e\notin I}D_e
 \prod_{e\in I}R_e,
 \label{eq:cisf-wave-expansion}
\end{equation}
so every subset $I\subseteq E$ of image edges occurs in the wavefunction.

In the equal-time correlator, the available image sets are restricted to graph cuts \cite{Donath:2024utn,Arkani-Hamed:2025mce}. On the full Euclidean time axis, each conformal internal edge contributes the factor $\mathrm{e}^{-y_e|t_u-t_v|}/(2y_e)$ regardless of the vertex time profile. For instance, with unit vertex measure the full-line correlator integral reads
\begin{equation}
 \mathcal{I}^C_G
 =
 \int_{\mathbb{R}^{|V|}}
 \prod_{v\in V}\dd t_v\,\mathrm{e}^{-x_v|t_v|}
 \prod_{e=(uv)\in E}
 \frac{\mathrm{e}^{-y_e|t_u-t_v|}}{2y_e}.
 \label{eq:cisf-full-line}
\end{equation}
Separating the branch signs by writing $t_v = c_v\tau_v$ with $\tau_v>0$ and $c_v=\pm 1$, each internal edge becomes
\begin{equation}
 \frac{\mathrm{e}^{-y_e|c_u\tau_u-c_v\tau_v|}}{2y_e}
 =
 \frac{1+c_u c_v}{2}D_e
 +
 \frac{1-c_u c_v}{2}R_e.
 \label{eq:cisf-orthant-edge}
\end{equation}
An edge is therefore direct when its endpoints lie on the same branch ($c_u=c_v$) and image when they lie on opposite branches ($c_u=-c_v$).

Let $A=\{v\in V: c_v=+1\}$ be the set of vertices on the positive branch. The image edges are precisely the edges crossing between $A$ and its complement,
\begin{equation}
 I = \delta A
 =
 \{e=(uv)\in E : |\{u,v\}\cap A|=1\}.
 \label{eq:cisf-cut}
\end{equation}
Thus the image sets that can enter a conformal correlator are exactly the graph cuts of $G$. This is the direct/image formulation of the vertex-induced restriction on correlator singularities \cite{Glew:2025arc,Arkani-Hamed:2025mce}. Here and below, a cut refers to the graph cut $\delta A$ selected by the branch assignment, whose edges carry opposite-branch (Wightman) propagators, rather than to a discontinuity of the integrated function as in unitarity cuts of Feynman integrals.

\begin{figure}[htbp]
 \centering
 \includegraphics[width=\textwidth]{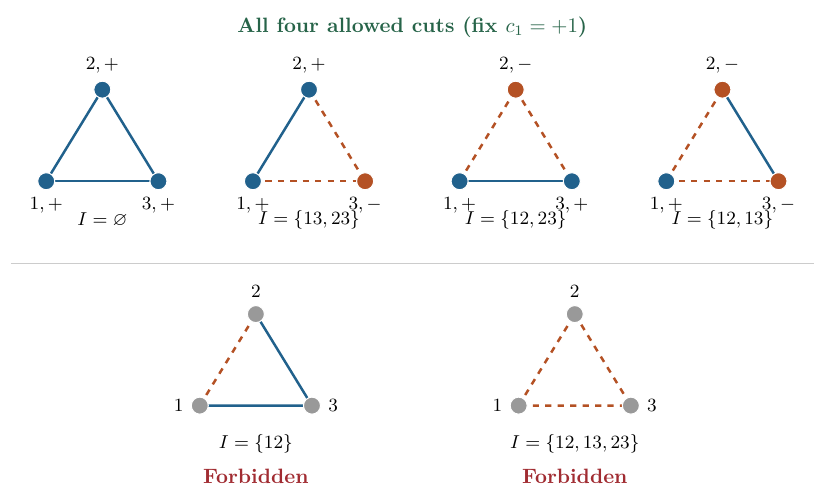}
 \caption{Allowed and forbidden image assignments on a triangle. Solid blue lines denote direct factors and dashed orange lines image factors. The upper row shows the four graph cuts, which contain zero or two image edges. The lower row contains one or three image edges and cannot be generated by any consistent assignment of contour branches.}
 \label{fig:cisf-triangle}
\end{figure}

The cut condition becomes especially simple on closed loops. Walking around any cycle $\gamma$ must return the vertex signs $c_v$ to their starting value, so every cycle contains an even number of image edges,
\begin{equation}
 (-1)^{\sum_{e\in\gamma}i_e} = 1,
 \label{eq:cisf-cycle}
\end{equation}
where $i_e=1$ for $e\in I$ and $i_e=0$ otherwise. Conversely, this parity condition is sufficient for a consistent branch assignment. A tree has no cycles and therefore allows every image set. A triangle, by contrast, admits only zero or two image edges. A single-image assignment is present in the wavefunction, but cannot occur in the conformal correlator, as illustrated in Figure~\ref{fig:cisf-triangle}.

To translate this image restriction into a statement about analytic structure, we track the logarithmic singularities of the integrated polylogarithms. For a pure weight-$w$ multiple polylogarithm (MPL), its total differential and symbol are defined recursively by \cite{Duhr:2012fh}
\begin{equation}
 \dd F^{(w)}
 =
 \sum_L F_L^{(w-1)}\,\dd\log L,
 \qquad
 \mathcal{S}[F^{(w)}]
 =
 \sum_L
 \mathcal{S}[F_L^{(w-1)}]\otimes L,
 \label{eq:intro-symbol-definition}
\end{equation}
where the irreducible logarithmic factors $L$, identified up to nonzero constant multiples, form the symbol alphabet. Rational poles in prefactors are kept separate from logarithmic letters. A lower-weight term multiplied by an energy-independent period, such as $\zeta_2\log L$, still depends on $L$ even though its top-weight symbol vanishes. We therefore retain lower-weight words together with their period coefficients when deciding whether a letter is present.

Let $R_C^{\mathrm{raw}}$ denote the set of candidate letters generated by all allowed correlator terms, including both graph cuts and endpoint contributions, and let $\mathcal{A}_W$ and $\mathcal{A}_C$ denote the actual wavefunction and correlator alphabets. We define the cut-excluded set
\begin{equation}
 \mathcal{M}_{\mathrm{CISF}}
 =
 \mathcal{A}_W \setminus R_C^{\mathrm{raw}},
 \qquad
 \mathcal{A}_C \subseteq R_C^{\mathrm{raw}}.
 \label{eq:cisf-missing-set}
\end{equation}
We refer to this source-level cut restriction as the \emph{Cut Image Sector Filter} (CISF). A letter in $\mathcal{M}_{\mathrm{CISF}}$ is present in the wavefunction, yet no allowed correlator cut can generate it.

Passing CISF does not by itself guarantee that a letter survives in $\mathcal{A}_C$. Terms with allowed image sets can still cancel when the contour branches and endpoint contributions are summed. The conformal triangle is the simplest graph in which both mechanisms occur together, and we examine it next.

\subsection{Two mechanisms in the conformal triangle}
\label{sec:cc-beyond-cisf}

For the conformally coupled cubic triangle at independent energies, removing common prefactors leaves twenty-eight symbol letters in the wavefunction and twelve in the correlator \cite{Chowdhury:2026dwm}. The sixteen missing letters divide into two groups,
\begin{equation}
 16 = 9 + 7,
\end{equation}
with nine excluded by CISF and seven cancelled after the allowed contributions are combined.

Label the internal edge energies by $y_1=y_{12}$, $y_2=y_{23}$, $y_3=y_{31}$, and write $K=x_1+x_2+x_3$. In any time ordering, resolving the exponentials in Eq.~\eqref{eq:cc-cubic-wave-integral} shows that a direct edge with $\tau_u<\tau_v$ shifts the rate at $\tau_u$ by $-y_e$ and at $\tau_v$ by $+y_e$, whereas an image edge shifts both rates by $+y_e$. As we will establish in Section~\ref{sec:symbology-of-seeds}, the candidate letters of an ordered integral are precisely these rates and their consecutive sums. Using this rule, the nine cut-excluded letters are
\begin{equation}
 \begin{aligned}
 \mathcal{M}_{\mathrm{CISF},\triangle}
 =\{&
 K+2y_1,\ K+2y_2,\ K+2y_3,
 \\
 &x_1+x_2+y_3-y_2,\ x_1+x_2-y_3+y_2,
 \\
 &x_1+x_3+y_1-y_2,\ x_1+x_3-y_1+y_2,
 \\
 &x_2+x_3+y_1-y_3,\ x_2+x_3-y_1+y_3
 \}.
 \end{aligned}
 \label{eq:cc-triangle-cisf}
\end{equation}
Generating any one of these nine combinations requires a single image edge on the triangle, which is forbidden by the even-cycle rule~\eqref{eq:cisf-cycle}.

The remaining seven missing letters are
\begin{equation}
 \begin{aligned}
 \mathcal{B}_\triangle
 =\{&
 K,\ x_1-y_1-y_3,\ x_2-y_1-y_2,\ x_3-y_3-y_2,
 \\
 &x_1+x_2-y_3-y_2,\ x_1+x_3-y_1-y_2,
 \\
 &x_2+x_3-y_1-y_3
 \}.
 \end{aligned}
 \label{eq:cc-triangle-beyond}
\end{equation}
Unlike the nine CISF letters, these forms already occur in the allowed all-direct sector. In the ordered region $\tau_1<\tau_2<\tau_3$, for example, the three exponential rates are
\begin{equation}
 \bigl(
 x_1-y_1-y_3,\;
 x_2+y_1-y_2,\;
 x_3+y_2+y_3
 \bigr),
 \label{eq:cc-triangle-example-rates}
\end{equation}
whose consecutive sums directly supply $x_1-y_1-y_3$, $x_1+x_2-y_2-y_3$, and $K$. Their absence from the correlator therefore cannot be explained by the graph-cut restriction.

Instead, these seven letters are removed by time-reflection symmetry. In conformally coupled $\varphi^3$ theory, the interaction Lagrangian~\eqref{eq:cc-cubic-rescaled-action} carries $a(\eta)=-1/(H\eta)$, and rotating the two half-line in--in branches onto $\eta=\ii\sigma\tau$ ($\sigma=\pm 1$, $\tau>0$) requires skirting the pole at $\eta=0$. Each oriented quarter-circle arc contributes $\ii\sigma(\ii\sigma\pi/2)=-\pi/2$, so the two arcs combine into a local endpoint term $-\pi\delta(t)$ on the full Euclidean axis $t=\sigma\tau$, while the bulk principal value carries the relative factor $-\ii\operatorname{sgn}(t)$ \cite{Donath:2024utn,Chowdhury:2025ohm}. Suppressing couplings and external factors, each vertex contributes
\begin{equation}
 V_x(t)
 =
 -\ii\int_0^\infty\dd q\,
 \operatorname{sgn}(t)\mathrm{e}^{-(x+q)|t|}
 -\pi\delta(t),
 \label{eq:cc-vertex-factor}
\end{equation}
while each internal edge contributes the even propagator of Eq.~\eqref{eq:cisf-full-line},
\begin{equation}
 G_y(t,u)=\frac{\mathrm{e}^{-y|t-u|}}{2y}.
 \label{eq:cc-edge-factor}
\end{equation}
Away from $t=0$, the vertex factor changes sign under $t\mapsto -t$, whereas the edge factors are invariant. Consequently, any connected bulk component $V_{\mathrm{int}}$ with an odd number of integrated vertices is odd under simultaneous reflection of its times and integrates to zero,
\begin{equation}
 \mathcal{K}_{V_{\mathrm{int}}}(-t)
 = (-1)^{|V_{\mathrm{int}}|}\mathcal{K}_{V_{\mathrm{int}}}(t),
 \qquad
 \int_{\mathbb{R}^{|V_{\mathrm{int}}|}}\mathcal{K}_{V_{\mathrm{int}}} = 0
 \quad\text{for odd }|V_{\mathrm{int}}|.
 \label{eq:cc-reflection}
\end{equation}
For the fully integrated triangle, $|V_{\mathrm{int}}|=3$, so the all-direct bulk integral that supplies the seven letters in $\mathcal{B}_\triangle$ cancels identically between the two reflected halves of the contour.

Could the local $-\pi\delta(t)$ endpoint terms restore any of these seven letters? With two vertices fixed at $t=0$, the remaining one-vertex component has $|V_{\mathrm{int}}|=1$ and vanishes by Eq.~\eqref{eq:cc-reflection}. With all three vertices at $t=0$, the result is rational and carries no logarithmic letters. With one vertex fixed at $t=0$, the remaining two integrated vertices form a shifted two-site exchange whose letters, as we will calculate explicitly in Section~\ref{sec:conformal-triangle-calibration}, contain none of the seven forms in Eq.~\eqref{eq:cc-triangle-beyond}. At the same time, all seven letters are genuinely present in the wavefunction: the all-direct triangle contains, for example, the word $[K,\,x_3-y_3-y_2,\,x_2-y_1+y_2]$ with nonzero coefficient, and explicit witnesses for all seven letters are collected in Appendix~\ref{app:witnesses}.

The conformal triangle thus separates correlator simplicity into two distinct physical mechanisms. Nine letters are excluded by CISF because no graph cut can produce them, while seven are generated by allowed all-direct terms and cancel under time reflection. Away from the conformal limit, inflationary couplings and mode functions can break these two mechanisms independently. To follow them systematically across inflationary models without burying cancellations inside separate special functions, we next reduce the ordered time integrals to a common family of seed integrals.

\section{Seed reduction and differential equations}
\label{sec:interactions-to-symbols}

\subsection{Ordered time integrals and boundary reduction}
\label{sec:time-ordered-integrals}
\label{sec:gkz-reduction-and-seeds}

Once we leave the conformal point, time-dependent couplings, derivative interactions, and inflationary mode functions multiply the Euclidean exponentials by arbitrary powers of time and logarithms. To evaluate these integrals in a uniform way while keeping the physical contour weights separate, we first resolve the propagator absolute values into time-ordered domains $0<\tau_1<\cdots<\tau_n<\infty$.

Within a fixed ordering $(v_1,\ldots,v_n)$ and a fixed direct/image assignment $I$, every exponential combines into $\exp(-\sum_{j=1}^n a_j\tau_j)$, where each linear rate $a_j$ is fixed by the external energies and internal edge signs. It is convenient to group consecutive rates into suffix sums,
\begin{equation}
 Z_j = \sum_{r=j}^n a_r,
 \qquad
 a_j = Z_j - Z_{j+1},
 \qquad
 Z_{n+1} = 0.
 \label{eq:ordered-suffix-rates}
\end{equation}
In terms of the positive time gaps $u_1=\tau_1$ and $u_j=\tau_j-\tau_{j-1}$, the exponent reads
\begin{equation}
 \sum_{j=1}^n a_j\tau_j = \sum_{j=1}^n Z_j u_j,
 \qquad u_j > 0.
 \label{eq:ordered-gap-variables}
\end{equation}
The large-time integral therefore converges whenever $\operatorname{Re}Z_j>0$ for all $j$, even when an individual rate $a_j$ is negative. All identities below are derived in this convergence domain and analytically continued with the Bunch--Davies vacuum prescription.

Expanding any polynomial factors from the reference modes reduces every ordered contribution to a linear combination of one standard integral family,
\begin{equation}
 J_{\mathbf{p},\mathbf{s}}(\mathbf{a})
 =
 \int_{0<\tau_1<\cdots<\tau_n<\infty}
 \prod_{j=1}^n
 \dd\tau_j\,
 \tau_j^{p_j+s_j-1}\mathrm{e}^{-a_j\tau_j},
 \qquad \mathbf{p}\in\mathbb{Z}^n.
 \label{eq:reduction-J-definition}
\end{equation}
Here the integers $p_j$ collect the time powers generated by scale factors, derivatives, and polynomial mode factors, while the noninteger twists $s_j = \beta_j + m_j\delta$ retain the profile exponents $\beta_j$ and the common endpoint regulator $\delta$. The integer $m_j$ counts how many vertex regulator factors $(\mu_{\rm ref}\tau_v)^\delta$ sit at $\tau_j$, and these integers add whenever a local contact or boundary merger identifies two vertex times. Logarithmic insertions $\log^\ell\tau_j$ follow directly from differentiating with respect to $\beta_j$. When a mode function involves an auxiliary integral, such as the exponential integral $E_1$ appearing in Section~\ref{sec:inflationary-models}, that auxiliary integration remains explicit outside $J_{\mathbf{p},\mathbf{s}}$. To assemble the complete wavefunction or correlator, we multiply each reduced integral by its physical couplings, momentum tensors, and contour weights. The finite part at $\delta=0$ is taken only after the full physical sum has been formed.

We now eliminate the integer powers $p_j$ while keeping the twists $\mathbf{s}$ exact. Differentiating Eq.~\eqref{eq:reduction-J-definition} with respect to a rate inserts $-\tau_j$ and raises the integer index by one,
\begin{equation}
 \partial_{a_j} J_{\mathbf{p},\mathbf{s}}(\mathbf{a})
 =
 -J_{\mathbf{p}+\mathbf{e}_j,\mathbf{s}}(\mathbf{a}).
 \label{eq:reduction-rate-shift}
\end{equation}
At the same time, integrating a total derivative in $\tau_j$ over the ordered simplex relates $J_{\mathbf{p},\mathbf{s}}$ to its adjacent-time boundaries. For $1\le j<n$, define the boundary merger operator $\mathsf{M}_j$ by setting $\tau_j=\tau_{j+1}$ and summing the adjacent data,
\begin{equation}
 (p_j,p_{j+1};s_j,s_{j+1};a_j,a_{j+1})
 \longmapsto
 (p_j+p_{j+1};s_j+s_{j+1};a_j+a_{j+1}).
 \label{eq:reduction-merge-data}
\end{equation}
Because the outer endpoints $\mathsf{M}_0$ and $\mathsf{M}_n$ vanish in the convergence domain, integration by parts gives
\begin{equation}
 \left(a_j\partial_{a_j} + p_j + s_j\right)
 J_{\mathbf{p},\mathbf{s}}
 =
 \mathsf{M}_j J_{\mathbf{p},\mathbf{s}}
 - \mathsf{M}_{j-1} J_{\mathbf{p},\mathbf{s}}.
 \label{eq:reduction-general-differential}
\end{equation}
As shown in Appendix~\ref{app:gkz-details}, Eq.~\eqref{eq:reduction-general-differential} also arises directly from the normalized GKZ system of the corresponding Euler integral \cite{Gelfand:1990bua,Grimm:2025zhv,Britto:2026qjn}. Substituting Eq.~\eqref{eq:reduction-rate-shift} turns this differential relation into an algebraic boundary recurrence,
\begin{equation}
 a_j J_{\mathbf{p}+\mathbf{e}_j,\mathbf{s}}
 =
 (p_j+s_j) J_{\mathbf{p},\mathbf{s}}
 - \mathsf{M}_j J_{\mathbf{p},\mathbf{s}}
 + \mathsf{M}_{j-1} J_{\mathbf{p},\mathbf{s}}.
 \label{eq:reduction-boundary-identity}
\end{equation}
An extra power of $\tau_j$ is thus traded algebraically for the same integral with a lower integer index together with two lower-dimensional faces on which adjacent times merge.

For a three-time integral, applying Eq.~\eqref{eq:reduction-boundary-identity} to the middle variable gives a concrete illustration,
\begin{equation}
 \begin{aligned}
 a_2 J_{(0,1,0),\mathbf{s}}(a_1,a_2,a_3)
 ={}& s_2 J_{\mathbf{0},\mathbf{s}}(a_1,a_2,a_3)\\
 &- J_{(0,0),(s_1,s_2+s_3)}(a_1,a_2+a_3)\\
 &+ J_{(0,0),(s_1+s_2,s_3)}(a_1+a_2,a_3).
 \end{aligned}
 \label{eq:reduction-triangle-middle}
\end{equation}
The extra factor of $\tau_2$ has disappeared, and the two boundary terms are precisely the faces $\tau_2=\tau_3$ and $\tau_1=\tau_2$.

We choose the zero-index integrals as our standard \emph{seed integrals},
\begin{equation}
 F_{n,\mathbf{s}}(\mathbf{a})
 := J_{\mathbf{0},\mathbf{s}}(\mathbf{a}),
 \qquad
 F_0 = 1,
 \qquad
 F_{1,s}(a) = \Gamma(s)a^{-s}.
 \label{eq:reduction-seed-definition}
\end{equation}
Positive indices $p_j$ are lowered recursively by Eq.~\eqref{eq:reduction-boundary-identity}, while negative indices can be raised by solving the same identity at generic twists. Since every boundary term has one fewer integration variable, repeated application expresses any $J_{\mathbf{p},\mathbf{s}}$ as a rational linear combination of seeds over partitions $\mathcal{P}$ into consecutive blocks,
\begin{equation}
 J_{\mathbf{p},\mathbf{s}}(\mathbf{a})
 =
 \sum_{\mathcal{P}}
 R_{\mathbf{p},\mathcal{P}}(\mathbf{a},\mathbf{s})
 F_{|\mathcal{P}|,\mathbf{s}_{\mathcal{P}}}(\mathbf{a}_{\mathcal{P}}),
 \qquad
 a_B = \sum_{j\in B}a_j,
 \quad
 s_B = \sum_{j\in B}s_j.
 \label{eq:reduction-to-seeds}
\end{equation}
Explicit two-time reductions and the Euler--GKZ derivation are collected in Appendix~\ref{app:gkz-details}.

\subsection{Exact $\dd\log$ differential equation and symbols}
\label{sec:symbology-of-seeds}

Once the integer powers have been reduced away, the remaining task is to determine the energy dependence of the seeds $F_{n,\mathbf{s}}(\mathbf{a})$. To keep logarithmic arguments dimensionless, we fix a reference scale $\mu_{\rm ref}>0$ and define
\begin{equation}
 \mathfrak{F}_{n,\mathbf{s}}(\mathbf{a})
 := \mu_{\rm ref}^{\sum_j s_j} F_{n,\mathbf{s}}(\mathbf{a}),
 \qquad
 \bar{a}_j := a_j/\mu_{\rm ref}.
 \label{eq:seed-dimensionless}
\end{equation}
At $\mathbf{p}=\mathbf{0}$, Eq.~\eqref{eq:reduction-general-differential} directly gives the derivative with respect to every rate $a_j$. Summing over $j=1,\ldots,n$ yields an exact $\dd\log$ differential equation for the seed family,
\begin{equation}
 \boxed{\displaystyle
 \dd\mathfrak{F}_{n,\mathbf{s}}
 =
 \sum_{j=1}^{n-1}
 (\mathsf{M}_j\mathfrak{F}_{n,\mathbf{s}})
 \,\dd\log\frac{a_j}{a_{j+1}}
 -
 \mathfrak{F}_{n,\mathbf{s}}
 \sum_{j=1}^n s_j\,\dd\log\bar{a}_j.
 }
 \label{eq:seed-dlog}
\end{equation}
Because the coincident-time face $\tau_j=\tau_{j+1}$ is the upper boundary of $\tau_j$ and the lower boundary of $\tau_{j+1}$, its contributions appear with opposite signs and combine into $\dd\log(a_j/a_{j+1})$. For the three-time seed, for example,
\begin{equation}
 \begin{aligned}
 \dd\mathfrak{F}_{3,\mathbf{s}}(a_1,a_2,a_3)
 ={}&
 \mathfrak{F}_{2,(s_1+s_2,s_3)}(a_1+a_2,a_3)\,\dd\log\frac{a_1}{a_2}\\
 &+ \mathfrak{F}_{2,(s_1,s_2+s_3)}(a_1,a_2+a_3)\,\dd\log\frac{a_2}{a_3}\\
 &- \mathfrak{F}_{3,\mathbf{s}}\sum_{j=1}^3 s_j\,\dd\log\bar{a}_j.
 \end{aligned}
 \label{eq:seed-triangle-dlog}
\end{equation}

Boundary conditions for Eq.~\eqref{eq:seed-dlog} follow immediately from setting the first rate to zero, which makes the $\tau_1$ integral elementary,
\begin{equation}
 \mathfrak{F}_{n,(s_1,s_2,\ldots,s_n)}(0,a_2,\ldots,a_n)
 =
 \frac{1}{s_1}\mathfrak{F}_{n-1,(s_1+s_2,s_3,\ldots,s_n)}(a_2,\ldots,a_n),
 \qquad
 \mathfrak{F}_{1,s}(a) = \Gamma(s)\bar{a}^{-s}.
 \label{eq:seed-boundary-data}
\end{equation}
The one-time gamma function fixes all integration constants, including energy-independent periods such as $\zeta_2$.

Equation~\eqref{eq:seed-dlog} governs both regimes studied in this paper. At finite rational twists $\mathbf{s}$, it defines the Gauss--Manin differential system for the algebraic periods analyzed in Section~\ref{sec:exact-parameters}. Near zero twists, writing $s_j=m_j\varepsilon$ and expanding $\mathfrak{F}_{n,\varepsilon\mathbf{m}} = \sum_r \varepsilon^r \mathfrak{F}_{n,\mathbf{m}}^{[r]}$ yields a pure recursion in the number of times and the Laurent order,
\begin{equation}
 \dd\mathfrak{F}_{n,\mathbf{m}}^{[r]}
 =
 \sum_{j=1}^{n-1}
 (\mathsf{M}_j\mathfrak{F}_{n,\mathbf{m}})^{[r]}
 \,\dd\log\frac{a_j}{a_{j+1}}
 -
 \sum_{j=1}^n m_j\mathfrak{F}_{n,\mathbf{m}}^{[r-1]}
 \,\dd\log\bar{a}_j.
 \label{eq:seed-coefficient-recursion}
\end{equation}
In inflationary expansions, the physical deformation parameters and the endpoint regulator are kept separate inside $s_j=\beta_j+m_j\delta$, and Eq.~\eqref{eq:seed-dlog} determines their multivariate Taylor coefficients in the same recursive way.

Because repeated adjacent mergers $\mathsf{M}_j$ replace neighboring rates only by their sums, the logarithmic differentials in Eq.~\eqref{eq:seed-dlog} immediately fix the candidate symbol alphabet of an ordered $n$-time seed,
\begin{equation}
 \mathcal{A}_n^{\mathrm{cand}}
 =
 \left\{
 \frac{a_i+a_{i+1}+\cdots+a_j}{\mu_{\rm ref}}
 : 1\le i\le j\le n
 \right\}.
 \label{eq:seed-candidate-alphabet}
\end{equation}
This justifies the consecutive-rate rule used in Section~\ref{sec:cc-beyond-cisf}. However, Eq.~\eqref{eq:seed-candidate-alphabet} gives only candidates: letters present in individual orderings can cancel when ordered pieces are combined. A simple illustration is the two-time shuffle identity,
\begin{equation}
 \mathfrak{F}_{2,(\delta,\delta)}(a,b)
 + \mathfrak{F}_{2,(\delta,\delta)}(b,a)
 =
 \mathfrak{F}_{1,\delta}(a)\,\mathfrak{F}_{1,\delta}(b).
 \label{eq:seed-two-time-shuffle}
\end{equation}
Each seed on the left carries the candidate letter $a+b$, whereas the factorized product on the right depends only on $a$ and $b$, so $a+b$ cancels in the sum.

To record both top-weight symbols and lower-weight period-weighted terms uniformly \cite{Goncharov:2010jf,Duhr:2011zq,Duhr:2012fh}, we express each integrated coefficient in iterated integrals of $\dd\log\ell$ from a common nonsingular base point, writing $[\ell_1,\ldots,\ell_w]$ with differentiation removing the last entry. After assembling a complete coefficient $X$, we collect all positive-length words into
\begin{equation}
 \mathcal{W}(X)
 =
 \bigoplus_{w\ge 1}
 \sum_{|\omega|=w} c_\omega\,\omega,
 \label{eq:seed-retained-words}
\end{equation}
where $c_\omega$ retains rational prefactors and energy-independent periods, and products are expanded by the shuffle identity. Thus $\zeta_2\log L$ contributes $\zeta_2[L]$. Changing the common base point adds only shorter suffixes and leaves the collected alphabet unchanged.

\subsection{Application to the conformal triangle}
\label{sec:conformal-triangle-calibration}

We now apply Eq.~\eqref{eq:seed-dlog} directly to the conformally coupled cubic triangle of Section~\ref{sec:cc-beyond-cisf} to obtain its complete reduced correlator and verify the twelve surviving letters.

For any subset $D\subseteq V$ of vertices fixed at the observation time $t=0$, let $V_{\mathrm{int}}=V\setminus D$ denote the remaining integrated vertices. Each branch assignment $c_v=\pm 1$ on $V_{\mathrm{int}}$ and its global reversal $-c_v$ share the same positive-time seeds, while their vertex sign weights add to
\begin{equation}
 \prod_{v\in V_{\mathrm{int}}}c_v + \prod_{v\in V_{\mathrm{int}}}(-c_v)
 =
 \bigl[1+(-1)^{|V_{\mathrm{int}}|}\bigr]\prod_{v\in V_{\mathrm{int}}}c_v.
 \label{eq:seed-triangle-reflected-sum}
\end{equation}
Since the endpoint regulator $(\mu_{\rm ref}|t_v|)^\delta$ is even under $t_v\mapsto -t_v$, the bulk sectors with $|V_{\mathrm{int}}|=3$ and $|V_{\mathrm{int}}|=1$ vanish identically before any expansion in $\delta$. The all-endpoint sector $|V_{\mathrm{int}}|=0$ gives the rational constant $-\pi^3/(8y_1y_2y_3)$.

The only nontrivial time-dependent contributions therefore come from the three one-endpoint sectors ($|V_{\mathrm{int}}|=2$). When vertex $3$ is fixed at $t=0$, its two adjacent edges shift the energies of the remaining two vertices to
\begin{equation}
 A = x_1 + y_3,
 \qquad
 B = x_2 + y_2,
 \qquad
 y = y_1.
 \label{eq:ordered-triangle-endpoint-data}
\end{equation}
Each ordered integral is directly a two-time seed $\mathfrak{F}_{2,(\delta,\delta)}(a,b)$ with rates fixed by the direct and image assignments. Because the two bulk vertices in Eq.~\eqref{eq:cc-vertex-factor} supply $(-\ii c_1)(-\ii c_2)=-c_1 c_2$ against the endpoint factor $-\pi$, pairing each branch assignment with its global reversal yields the regulated endpoint block \cite{Donath:2024utn,Chowdhury:2025ohm,Chowdhury:2026dwm}
\begin{equation}
 \begin{aligned}
 \mathcal{E}_\delta(A,B;y)
 := 2\bigl[&
 \mathfrak{F}_{2,(\delta,\delta)}(A-y,B+y)
 +\mathfrak{F}_{2,(\delta,\delta)}(B-y,A+y)\\
 &-\mathfrak{F}_{2,(\delta,\delta)}(A+y,B+y)
 -\mathfrak{F}_{2,(\delta,\delta)}(B+y,A+y)\bigr],\\
 \mathcal{C}_{\triangle,\{3\},\delta}^{\mathrm{cc}\,\varphi^3}
 &= \frac{\pi}{8y_1y_2y_3}\mathcal{E}_\delta(A,B;y).
 \end{aligned}
 \label{eq:ordered-triangle-endpoint-block}
\end{equation}

Solving the two-time case of Eq.~\eqref{eq:seed-dlog} (detailed in Appendix~\ref{app:gkz-details}) shows that all $1/\delta^2$ and $1/\delta$ poles, together with the logarithmic $\gamma_E$ and $\zeta_2$ terms, cancel across the four seeds in Eq.~\eqref{eq:ordered-triangle-endpoint-block}. This leaves the finite weight-two function
\begin{equation}
 \begin{aligned}
 \mathcal{E}(A,B;y)
 := \lim_{\delta\to 0}\mathcal{E}_\delta(A,B;y)
 = 2\biggl[&
 \operatorname{Li}_2\!\left(-\frac{A-y}{B+y}\right)
 +\operatorname{Li}_2\!\left(-\frac{B-y}{A+y}\right)\\
 &-\operatorname{Li}_2\!\left(-\frac{A+y}{B+y}\right)
 -\operatorname{Li}_2\!\left(-\frac{B+y}{A+y}\right)
 \biggr].
 \end{aligned}
 \label{eq:seed-triangle-finite-block}
\end{equation}
Summing the three cyclic one-endpoint blocks and the all-endpoint constant gives the complete reduced triangle correlator,
\begin{equation}
 \begin{aligned}
 \mathcal{C}_\triangle^{\mathrm{cc}\,\varphi^3}
 &=
 \frac{\pi}{8y_1y_2y_3}\sum_{i=1}^3\mathcal{E}(A_i,B_i;y_{i+1})
 -\frac{\pi^3}{8y_1y_2y_3},\\
 A_i &= x_{i+1} + y_i,
 \qquad
 B_i = x_{i-1} + y_{i-1},
 \qquad i\ \text{cyclic}.
 \end{aligned}
 \label{eq:seed-triangle-correlator}
\end{equation}

From Eq.~\eqref{eq:seed-triangle-finite-block}, each block has symbol
\begin{equation}
 \mathcal{S}[\mathcal{E}(A,B;y)]
 =
 2\left[
 \frac{B+y}{A+B}\otimes\frac{A-y}{A+y}
 +
 \frac{A+y}{A+B}\otimes\frac{B-y}{B+y}
 \right],
 \label{eq:seed-triangle-block-symbol}
\end{equation}
which depends on the five letters $A\pm y$, $B\pm y$, and $A+B$. Substituting the three cyclic shifts and collecting equal words yields the exact twelve-letter correlator alphabet,
\begin{equation}
 \begin{aligned}
 \mathcal{A}_{C,\triangle}
 =\bigl\{&
 x_i+y_{i-1}+y_i,\quad
 x_i+y_{i-1}-y_i,\quad
 x_i-y_{i-1}+y_i,\\
 &K-x_i+y_{i-1}+y_i
 : i=1,2,3\bigr\},
 \end{aligned}
 \label{eq:seed-triangle-final-alphabet}
\end{equation}
confirming directly that
\begin{equation}
 \mathcal{A}_{W,\triangle}\setminus\mathcal{A}_{C,\triangle}
 =
 \mathcal{M}_{\mathrm{CISF},\triangle}
 \sqcup\mathcal{B}_\triangle,
 \qquad
 |\mathcal{M}_{\mathrm{CISF},\triangle}|=9,
 \quad
 |\mathcal{B}_\triangle|=7.
 \label{eq:seed-triangle-missing-letters}
\end{equation}
With the seed reduction and exact differential equations in hand, we now introduce inflationary time dependence and follow how these missing letters behave in spectator and Goldstone models.

\section{Simplicity in inflationary models}
\label{sec:inflationary-models}
\label{sec:mpl-coefficients}

In the conformal triangle, the nine CISF exclusions rely on the plane-wave form of the conformal propagator, whereas the seven reflection cancellations rely on the branch-reversal symmetry of the conformal vertex. During inflation, couplings and kinetic coefficients evolve in time, so these two features need not fail together. We can therefore test them separately: first by changing only the interaction time profiles while keeping conformal propagators fixed (Section~\ref{sec:spectator-restoration}), and then by letting the internal propagator evolve as well (Section~\ref{sec:layer-source}). Finally, we turn to a Goldstone five-point exchange in which the letters of interest are created only by inflationary mode corrections, and ask whether the correlator delays their appearance (Section~\ref{sec:goldstone-delays}).

Before analyzing each model, we fix how wavefunction and correlator alphabets are compared in physical observables. All vertex and edge energies are expressed through the external and loop spatial momenta,
\begin{equation}
 x_v = \sum_{a\in E_v} k_a,
 \qquad
 k_a = |\mathbf{k}_a|,
 \qquad
 y_e = |\mathbf{p}_e(\mathbf{k},\boldsymbol{\ell})|,
 \qquad
 \sum_a \mathbf{k}_a = 0,
 \label{eq:mpl-physical-energy-map}
\end{equation}
where $E_v$ is the set of external legs entering vertex $v$. Irreducible logarithmic factors that differ by a nonzero constant define the same physical letter,
\begin{equation}
 \ell_1 \sim \ell_2
 \quad\Longleftrightarrow\quad
 \ell_1 = c\,\ell_2
 \ \text{on the physical kinematic patch},
 \qquad c\ne 0.
 \label{eq:mpl-physical-letter-class}
\end{equation}
For the folded energy combinations used in the Goldstone exchange below,
\begin{equation}
 K = \sum_{a=1}^N k_a,
 \qquad
 L_R = K - 2\sum_{a\in R} k_a,
 \qquad
 L_{R^c} = -L_R,
 \quad
 [L_{R^c}] = [L_R],
 \label{eq:mpl-complementary-letters}
\end{equation}
a subset $R$ and its complement $R^c$ therefore represent the same physical letter.

We expand the complete wavefunction and correlator coefficients around zero in the independent deformation parameters $\boldsymbol{\theta}$. Let $X_{\mathbf{n}}^{\mathrm{phys}}$ ($X=W,C$) denote the coefficient of $\boldsymbol{\theta}^{\mathbf{n}}\mathbf{g}^{\mathbf{m}}$ at fixed coupling monomial $\mathbf{g}^{\mathbf{m}}$. This coefficient includes all leg assignments, topologies, and local contact terms. For the correlator, it also includes the factorized Born-rule products of lower-point coefficients, which we call proper cuts. Physical momentum conservation is imposed before collecting identical words, and the endpoint regulator $\delta$ does not contribute to the deformation degree $|\mathbf{n}|=\sum_i n_i$. Let $\Pi_{[\ell]}$ project the retained words $\mathcal{W}(X_{\mathbf{n}}^{\mathrm{phys}})$ onto words containing $[\ell]$ in any entry. We define the first-appearance degree and correlator delay by
\begin{equation}
 \boxed{\begin{gathered}
 d_X([\ell])
 = \min\bigl\{|\mathbf{n}| : \Pi_{[\ell]}\mathcal{W}(X_{\mathbf{n}}^{\mathrm{phys}}) \ne 0\bigr\},
 \qquad X=W,C,
 \qquad \min\varnothing = \infty,\\
 \Delta([\ell]) = d_C([\ell]) - d_W([\ell]).
 \end{gathered}}
 \label{eq:mpl-first-appearance}
\end{equation}
A letter removed by a cancellation at the undeformed point has $d_W=0$ and $d_C>0$, whereas $d_C=\infty$ indicates absence from every finite Taylor coefficient. The cumulative alphabet through degree $D$ is denoted $\mathcal{A}_X^{\le D} = \{[\ell] : d_X([\ell])\le D\}$.

\subsection{Profile deformations in spectator loops}
\label{sec:spectator-restoration}

To isolate the effect of time-dependent interaction profiles while keeping conformal propagators unchanged, we couple the inflationary clock to a conformally coupled spectator $\sigma$ on the de Sitter background $a(\eta)=-1/(H_*\eta)$ ($H_*>0$). The clock $T=t_c+\pi$ shifts cosmic time $t_c$ by the Goldstone boson $\pi$ of broken time translations \cite{Cheung:2007st}, with $\delta\phi=\dot{\bar\phi}\pi$ at linear order for a single inflaton. In the decoupling limit, where metric mixing is neglected, we study the connected equal-time correlators $\mathcal{C}_n=\langle\pi_{\mathbf{k}_1}\cdots\pi_{\mathbf{k}_n}\rangle_c^{\prime}$. Passing to curvature correlators via $\zeta=-H_*\pi$ at linear order would additionally require gravitational interactions and the nonlinear conversion \cite{Maldacena:2002vr}.

In this subsection, we take a constant clock kinetic coefficient $A_{\pi *}>0$ and unit sound speed,
\begin{equation}
 S_{2,\pi}^{(0)}
 =
 \int \dd\eta\,\dd^3x\,
 a^2 A_{\pi *}
 \left[(\pi')^2 - (\boldsymbol{\nabla}\pi)^2\right],
\end{equation}
whose Bunch--Davies Euclidean mode ($\eta=\ii t$, $t>0$) and tree-level power spectrum are \cite{Bunch:1978yq}
\begin{equation}
 f_0(kt) = (1+kt)\mathrm{e}^{-kt},
 \qquad
 \partial_t f_0(kt) = -k^2 t\,\mathrm{e}^{-kt},
 \qquad
 P_0(k) = \frac{H_*^2}{4A_{\pi *}k^3}.
 \label{eq:models-clock-h0}
\end{equation}
Writing time profiles as powers of $\widehat{\tau}=-\eta/t_*$ ($t_*>0$), we couple the clock to the spectator $\sigma$ through
\begin{equation}
 \begin{aligned}
 S_{2,\sigma}
 &=
 -\frac{1}{2}\int \dd^4x\sqrt{-g}\,
 \left[(\partial\sigma)^2 + \frac{R}{6}\sigma^2\right],
 \\
 S_\mu
 &=
 \frac{1}{2}\int \dd^4x\sqrt{-g}\,\mu(T)\,\delta g^{00}\,\sigma^2,
 \qquad
 \delta g^{00} = g^{\mu\nu}\partial_\mu T\partial_\nu T + 1,
 \\
 \frac{\mu(T)}{a(T)}
 &=
 \bar\mu_0 + \bar\mu_+\widehat{\tau}^\alpha + \bar\mu_-\widehat{\tau}^{-\alpha}.
 \end{aligned}
 \label{eq:models-spectator-action}
\end{equation}
For $\chi=a\sigma$, the spectator mode is $\mathrm{e}^{-yt}$ with spectrum $1/(2y)$, and expanding $\delta g^{00}$ yields the cubic vertex $\mathcal{L}_{\pi\chi^2} = -a\mu\pi'\chi^2$. Since $\partial_t f_0(kt)=-k^2 t\,\mathrm{e}^{-kt}$, each $\bar\mu_+$ vertex with clock energy $k$ and spectator energies $y,y'$ contributes the Euclidean time kernel $t^{\alpha-1}\mathrm{e}^{-(k+y+y')t}$, multiplied by $\bar\mu_+ k^2/(H_*^2 t_*^\alpha)$ and a branch-dependent contour phase. At $\alpha=0$, this reduces directly to the $\dd t/t$ kernel of conformal $\varphi^3$ theory, so $\alpha$ measures the departure from the conformal vertex profile.

We compute the connected one-loop $N$-point clock correlator at fixed coupling monomial $\bar\mu_+^N$ and fixed spatial loop momentum. Because the vertices are cubic and no induced contacts enter at this order, the complete one-loop sum runs over the set $\mathfrak{C}_N$ of labeled spectator cycles. There is one bubble ($N=2$), one triangle ($N=3$), three labeled boxes ($N=4$), and twelve labeled pentagons ($N=5$). On a cycle $G$ with image-edge set $I$, the positive-time integral is
\begin{equation}
 \mathcal{I}_{G,I}(\alpha)
 =
 \int_{(0,\infty)^N}
 \prod_{a=1}^N\bigl(\dd t_a\,t_a^{\alpha-1}\mathrm{e}^{-k_a t_a}\bigr)
 \prod_{\substack{e=(uv)\\e\notin I}}\mathrm{e}^{-y_e|t_u-t_v|}
 \prod_{\substack{e=(uv)\\e\in I}}\mathrm{e}^{-y_e(t_u+t_v)}.
 \label{eq:S-image-integral}
\end{equation}

The branch-dependent contour weights follow directly from rotating conformal time onto the two in--in branches. Setting $\eta = \ii\epsilon_a t_a$ with $\epsilon_a=\pm 1$ multiplies each $\bar\mu_+$ vertex by $(\ii\epsilon_a)(-\ii\epsilon_a)^{\alpha} = \mathrm{e}^{\ii\epsilon_a\pi(1-\alpha)/2}$, while edges joining opposite branches form the graph cut $I_{\boldsymbol{\epsilon}} = \{uv : \epsilon_u \ne \epsilon_v\}$. Pairing each branch assignment $\boldsymbol{\epsilon}$ with its global reversal $-\boldsymbol{\epsilon}$ produces a cosine factor in the correlator, whereas the wavefunction sums all image sets with alternating signs \cite{Chowdhury:2025ohm,Chowdhury:2026dwm},
\begin{equation}
 \begin{gathered}
 \begin{aligned}
 \widehat{C}_G(\alpha)
 &= \sum_{\boldsymbol{\epsilon}/\pm}
 c_{\boldsymbol{\epsilon}}(\alpha)\,
 \mathcal{I}_{G,I_{\boldsymbol{\epsilon}}}(\alpha),\\
 \widehat{W}_G(\alpha)
 &= p_N(\alpha)\sum_{I\subseteq E(G)}(-1)^{|I|}
 \mathcal{I}_{G,I}(\alpha),
 \end{aligned}\\
 c_{\boldsymbol{\epsilon}}(\alpha)
 = 2\cos\!\left[\frac{\pi(1-\alpha)}{2}\sum_{a=1}^N \epsilon_a\right],
 \qquad
 p_N(\alpha) = \ii^N \mathrm{e}^{-\ii\pi N\alpha/2} = \mathrm{e}^{\ii\pi N(1-\alpha)/2}.
 \end{gathered}
 \label{eq:S-W-assembly}
\end{equation}
On a cycle, the empty image set gives the uncut term and the nonempty cuts give the proper cuts. Restoring the vertex normalizations and external spectra yields the physical coefficients
\begin{equation}
 \begin{aligned}
 [\bar\mu_+^N]W_N
 &= \sum_{G\in\mathfrak{C}_N}\mathcal{N}_G(\alpha)\widehat{W}_G(\alpha),\\
 \widetilde{C}_N^{(+)}
 := \frac{[\bar\mu_+^N]\mathcal{C}_N}{\prod_a P_0(k_a)}
 &= \sum_{G\in\mathfrak{C}_N}\mathcal{N}_G(\alpha)\widehat{C}_G(\alpha),\\
 \mathcal{N}_G(\alpha)
 &= \frac{2^N\prod_a k_a^2}{S_G H_*^{2N}t_*^{N\alpha}\prod_{e\in E(G)}(2y_e)},
 \end{aligned}
 \label{eq:S-physical-normalization}
\end{equation}
with symmetry factor $S_G=2$ for the bubble and $S_G=1$ for $N\ge 3$. Because the time kernel is a pure power $t^{\alpha-1}$ with no polynomial factor, splitting Eq.~\eqref{eq:S-image-integral} into time orderings $\sigma$ writes the correlator directly in terms of zero-index seeds,
\begin{equation}
 \widehat{C}_G(\alpha)
 =
 \sum_{\boldsymbol{\epsilon}/\pm}\sum_\sigma
 c_{\boldsymbol{\epsilon}}(\alpha)\,
 F_{N,\alpha\mathbf{1}}(\mathbf{a}_{\sigma,I_{\boldsymbol{\epsilon}}}).
 \label{eq:S-ordered-seeds}
\end{equation}
For $\alpha>0$ the integrals converge. Expanding around $\alpha=0$ uses the common endpoint regulator $\delta$ of Section~\ref{sec:interactions-to-symbols}.

We apply Eq.~\eqref{eq:S-ordered-seeds} first to the bubble and the triangle. For the bubble, writing $k=|\mathbf{k}|$, $q=|\boldsymbol{\ell}|$, $r=|\mathbf{k}-\boldsymbol{\ell}|$, $g=q+r$, and $b=k+g$, the cumulative alphabets through degree two are
\begin{equation}
 \begin{aligned}
 \mathcal{A}_W^{\le 2}
 &= \{b,\; g-k,\; k,\; k+q,\; k+r,\; k+q-r,\; k+r-q\},\\
 \mathcal{A}_C^{\le 2}
 &= \{b,\; g-k,\; k\}.
 \end{aligned}
 \label{eq:S-bubble-alphabets}
\end{equation}
Each of the four letters missing from $\mathcal{A}_C$ requires a single image edge, whereas a bubble cut contains zero or two. Because a vertex profile changes only the time powers and leaves the propagator rates intact, no allowed source is created for these four letters, and they stay absent to every finite order.

For the triangle, Eq.~\eqref{eq:S-W-assembly} separates the uncut term from the three two-edge cuts,
\begin{equation}
 \widehat{C}_\triangle(\alpha)
 =
 -2\sin\frac{3\pi\alpha}{2}\,\mathcal{I}_{\triangle,\varnothing}(\alpha)
 +2\sin\frac{\pi\alpha}{2}\sum_{|I|=2}\mathcal{I}_{\triangle,I}(\alpha).
 \label{eq:S-triangle-C}
\end{equation}
With $x_i=k_i$, the sixteen letters absent at $\alpha=0$ split into the nine CISF letters $\mathcal{M}_{\mathrm{CISF},\triangle}$ of Eq.~\eqref{eq:cc-triangle-cisf} and the seven reflection-cancelled letters $\mathcal{B}_\triangle$ of Eq.~\eqref{eq:cc-triangle-beyond}. The nine CISF letters behave just as in the bubble: each requires a single image edge, so all nine remain absent at every finite order.

The seven letters in $\mathcal{B}_\triangle$, by contrast, already have nonzero word coefficients in $\mathcal{I}_{\triangle,\varnothing}(0)$ (Appendix~\ref{app:witnesses}). Two-edge cuts cannot supply them because every rate sum of a two-edge cut carries positive signs on its image energies. Their correlator coefficient is therefore the coefficient in $\mathcal{I}_{\triangle,\varnothing}(\alpha)$ multiplied by $-2\sin(3\pi\alpha/2) = -3\pi\alpha + O(\alpha^3)$ (equivalently, the uncut wavefunction coefficient multiplied by $-2\sin(3\pi\alpha/2)/p_3(\alpha) = -3\pi\ii\alpha + O(\alpha^2)$), so all seven return at first order ($d_C=1$). For instance, the word $[K,k_3-y_2-y_3,k_2-y_1+y_2]$ has coefficient $\ii$ in $[\alpha^0]\widehat{W}_\triangle$ and $3\pi$ in $[\alpha^1]\widehat{C}_\triangle$. Across degrees zero, one, and two, the wavefunction alphabets retain $7$ bubble and $28$ triangle letters, while the correlator alphabets have sizes $(3,3,3)$ and $(12,19,19)$.

Mixed profile couplings illustrate the same phase control. At order $\bar\mu_0^{n_0}\bar\mu_+^{n_+}\bar\mu_-^{n_-}$ with $n_0+n_++n_-=3$, summing over placements gives the uncut coefficient $-2\sin(\pi Q\alpha/2)$, where $Q=n_+-n_-$. Every placement shares the same conformal reference coefficient for $\mathcal{B}_\triangle$, and endpoint terms cannot supply these letters. The seven letters therefore return at degree one whenever $Q\ne 0$ (such as $\bar\mu_0^2\bar\mu_+$), but remain absent at every finite order when $Q=0$ (such as $\bar\mu_0\bar\mu_+\bar\mu_-$).

The same contour phase governs larger spectator cycles and separates even and odd polygons cleanly. Setting $q_S = |\boldsymbol{\ell}+\sum_{a\in S}\mathbf{k}_a|$, consider the all-direct letter
\begin{equation}
 L_N = \sum_{a=2}^N k_a - q_\varnothing - q_{\{1\}}.
 \label{eq:S-cycle-target}
\end{equation}
Because any image edge either adds $+2q_e$ or flips a sign required by $L_N$, only the uncut cycle can generate this letter. Summing all labeled cycles in $\mathfrak{C}_N$ gives the exact ratio between correlator and wavefunction word coefficients (derived in Appendix~\ref{app:profile-larger-cycles}),
\begin{equation}
 \Pi_{[L_N]}\mathcal{W}(\widetilde{C}_N^{(+)})
 =
 \left[1 + (-1)^N \mathrm{e}^{\ii\pi N\alpha}\right]
 \Pi_{[L_N]}\mathcal{W}([\bar\mu_+^N]W_N),
 \label{eq:S-cycle-return}
\end{equation}
where the wavefunction projection on the right is already nonzero at $\alpha=0$.

Notice that the multiplier $1+(-1)^N\mathrm{e}^{\ii\pi N\alpha}$ is precisely the ratio $c_\varnothing(\alpha)/p_N(\alpha)$ from Eq.~\eqref{eq:S-W-assembly}. At $\alpha=0$, it equals $2$ for the box ($N=4$), so $L_4$ is already present at degree zero, whereas it has a simple zero for the pentagon ($N=5$), restoring $L_5$ at degree one (Table~\ref{tab:S-profile-alphabets}). As we will see in Section~\ref{sec:exact-cycle-selection}, the very same phase factor develops new zeros at finite rational values of $\alpha$, leading to period exclusions even in the box.

\begin{table}[!htb]
\centering
\begin{tabular}{llccc}
\hline
Graph or coupling & Selected letters & $d_W$ & $d_C$ & $\Delta$\\
\hline
Bubble & Four single-image letters & $0$ & $\infty$ & ---\\
Triangle, $\bar\mu_+^3$ & $\mathcal{B}_\triangle$ (seven)
 & $0$ & $1$ & $1$\\
Triangle, $\bar\mu_+^3$ & $\mathcal{M}_{\mathrm{CISF},\triangle}$ (nine)
 & $0$ & $\infty$ & ---\\
Triangle, $Q\ne 0$ & $\mathcal{B}_\triangle$ & $0$ & $1$ & $1$\\
Triangle, $Q=0$ & $\mathcal{B}_\triangle$ & $0$ & $\infty$ & ---\\
Box & $L_4$ & $0$ & $0$ & $0$\\
Pentagon & $L_5$ & $0$ & $1$ & $1$\\
\hline
\end{tabular}
\caption{First appearance under profile deformation at fixed spatial loop momentum. The box and pentagon rows include all three and twelve labeled cycles, respectively. Degrees count powers of $\alpha$, and a dash indicates that $\Delta$ is undefined because $d_C=\infty$.}
\label{tab:S-profile-alphabets}
\end{table}

\subsection{The rolling spectator triangle}
\label{sec:layer-source}

Profile deformations thus lift the seven reflection cancellations in the triangle, while leaving all nine CISF exclusions untouched because conformal propagators supply image edges only between opposite branches. We now ask whether those nine exclusions survive when the evolving inflaton modifies the internal propagator itself.

To test this in a covariant model, we keep an external spectator $\chi$ conformal and give an internal spectator $\psi$ an inflaton-dependent kinetic coefficient \cite{DiMarco:2002eb,Reece:2022soh},
\begin{equation}
 \begin{aligned}
 \frac{\mathcal{L}}{\sqrt{-g}} ={}&
 \frac{M^2 R}{2} - \frac{1}{2}(\partial\phi)^2 - V(\phi)
 - \frac{1}{2}(\partial\chi)^2 - \frac{R\chi^2}{12}\\
 &-\frac{Z(\phi)}{2}\left((\partial\psi)^2 + \frac{R}{6}\psi^2\right)
 +\frac{g}{2}\chi\psi^2 - \frac{\lambda_\psi}{4}\psi^4.
 \end{aligned}
 \label{eq:spectator-action}
\end{equation}
Taking $Z(\phi)=Z_*\mathrm{e}^{b(\phi-\phi_*)/M}$ on a power-law inflationary background with an exponential potential (given explicitly in Appendix~\ref{app:rolling-background}), the background evolves as
\begin{equation}
 Z = Z_*\widehat{\tau}^{-\kappa},
 \qquad
 a = a_*\widehat{\tau}^{-p},
 \qquad
 p = 1 + O(\kappa^2).
 \label{eq:rolling-background-summary}
\end{equation}
To linear order in the rolling parameter $\kappa$, the spacetime geometry remains de Sitter while the kinetic coefficient of $\psi$ evolves. Our observable is the connected $\chi^3$ one-loop integrand at order $g^3\lambda_\psi^0$ and fixed spatial loop momentum, whose time integrals reduce at $\kappa=0$ to the conformal triangle of Section~\ref{sec:cc-beyond-cisf} with $x_i=k_i$.

In terms of $u=a\psi$, the cubic interaction reads $(g/2)a(a\chi)u^2$, and $a\chi$ has Euclidean mode $\mathrm{e}^{-kt}$ and spectrum $1/(2k)$. Labeling internal energies cyclically by $y_i$ on edge $(i,i+1)$, the primed connected correlator is
\begin{equation}
 \begin{aligned}
 [g^3]\mathcal{C}_{a\chi,3}
 ={}&\frac{a_*^3}{8k_1k_2k_3}\operatorname{FP}_{\delta=0}
 \sum_{\epsilon_1,\epsilon_2,\epsilon_3=\pm 1}
 \int_{(0,\infty)^3}\prod_{i=1}^3\left[
 \dd t_i\left(\frac{-\ii\epsilon_i t_i}{t_*}\right)^{\delta-p}
 \mathrm{e}^{-k_i t_i}\right]\\
 &\hspace{5cm}\times
 \prod_{i=1}^3 G^u_{\epsilon_i\epsilon_{i+1}}(y_i;t_i,t_{i+1}),
 \end{aligned}
 \label{eq:rolling-correlator-integral}
\end{equation}
where $G^u$ is the $u$ propagator including $Z_*$, and the $\chi$ correlator follows upon multiplying by $a_0^{-3}$ at the observation time.

The decisive change appears in the internal propagator. At first order in $\kappa$, the same-branch propagator acquires an image-like exponential,
\begin{equation}
 [\kappa]\bigl(G^u_{++} - G^u_{--}\bigr)(y;t,s)
 =
 \frac{\ii\pi}{2Z_* y}\left[-\mathrm{e}^{-y|t-s|} + 3\mathrm{e}^{-y(t+s)}\right].
 \label{eq:spectator-image}
\end{equation}
The second exponential depends on $t+s$ even though both vertices lie on the same branch. The branch assignments themselves are unchanged, but the graph-cut restriction of Refs.~\cite{Donath:2024utn,Arkani-Hamed:2025mce} relies on the conformal propagator, whose same-branch exponentials depend only on $|t-s|$. An image-like exponential can therefore now occur on an uncut edge, and the cut restriction no longer constrains the exponentials. Moreover, because Eq.~\eqref{eq:spectator-image} enters the difference $G^u_{++}-G^u_{--}$, this correction has opposite signs on the two branches and breaks time-reflection cancellation as well. Evolving the internal propagator therefore lifts both conformal mechanisms at once.

Expanding Eq.~\eqref{eq:rolling-correlator-integral} to first order in $\kappa$ isolates the terms capable of supplying the sixteen missing triangle letters. In units of $\pi/(64H_*^3 Z_*^3 k_1 k_2 k_3 y_1 y_2 y_3)$, the factor $3$ and relative minus sign in Eq.~\eqref{eq:spectator-image} directly produce
\begin{equation}
 3\left[
 \sum_{|I|=1}\mathcal{I}_{\triangle,I}(0)
 -\mathcal{I}_{\triangle,\varnothing}(0)
 -\sum_{(v,e)}\bigl(E_{ve}^{\mathrm{dir}} - E_{ve}^{\mathrm{img}}\bigr)
 \right],
 \label{eq:rolling-first-order-decomposition}
\end{equation}
where $\mathcal{I}_{\triangle,I}$ is the cycle integral of Eq.~\eqref{eq:S-image-integral}. The final sum collects one-endpoint terms generated by the finite part when one vertex sits at $t=0$ and an incident edge $e$ joins it to vertex $v$, carrying the first-order $u$-mode correction proportional to $\mathrm{e}^{y_e t_v}E_1(2y_e t_v)$. Here $\mathrm{dir}$ and $\mathrm{img}$ label whether the propagator between the remaining two integrated vertices is direct or image, and the sum runs over all incident pairs $(v,e)$ and compatible time orderings. Using the integral representation \cite{NISTDLMF62}
\begin{equation}
 E_1(2\omega t)
 =
 \int_{2\omega}^{\infty}\frac{\dd\rho}{\rho}\mathrm{e}^{-\rho t}
 =
 \int_t^\infty \frac{\dd s}{s}\mathrm{e}^{-2\omega s},
 \qquad \omega,t>0,
 \label{eq:ordered-E1-representation}
\end{equation}
we see that the mode correction simply shifts the rate at $v$ by $-2y_e$ while introducing an ordered auxiliary time $s>t_v$ with rate $+2y_e$ and measure $\dd s/s$. Every term in Eq.~\eqref{eq:rolling-first-order-decomposition} therefore reduces to three-time zero-index seeds $F_{3,\mathbf{s}}(\mathbf{a}_\sigma)$, while two-endpoint terms cancel in the branch sum and the three-endpoint term carries no logarithms.

Writing $K=k_1+k_2+k_3$ with cyclic index $j=1,2,3$, the sixteen target letters are
\begin{equation}
 \begin{aligned}
 A &= K, & B_j &= K-k_j-y_{j-1}-y_j,\\
 C_j &= K+2y_j, & D_j &= K-k_j+y_j-y_{j-1},\\
 E_j &= K-k_j-y_j+y_{j-1}, & F_j &= K-k_j-k_{j+1}-y_{j-1}-y_{j+1}.
 \end{aligned}
 \label{eq:rolling-triangle-letter-classes}
\end{equation}
To see how one of the previously forbidden CISF letters is generated, take the single-image sector $I=\{e_1\}$ with ordering $t_3<t_2<t_1$. The consecutive rate sums of Eq.~\eqref{eq:seed-candidate-alphabet} are precisely $F_1$, $D_1$, and $C_1$. Applying the seed recursion~\eqref{eq:seed-coefficient-recursion} gives coefficient $-1$ for the word $[C_1,D_1,F_1]$, which the prefactor $3$ in Eq.~\eqref{eq:rolling-first-order-decomposition} turns into $-3$. Because no other image set contains $C_1$ and endpoint terms lack one external energy, this word survives the complete sum. One surviving witness for each of the sixteen letters is listed in Table~\ref{tab:rolling-triangle-coefficients}.

\begin{table}[!htb]
\centering
\begin{tabular}{lllr}
\hline
Letters & Conformal mechanism & Word & Coefficient\\
\hline
$A$ & Reflection-cancelled & $[K,B_1,F_1]$ & $3$\\
$B_j,F_j$ & Reflection-cancelled & $[K,B_j,F_j]$ & $3$\\
$C_j,D_j$ & Cut-excluded (CISF) & $[C_j,D_j,F_j]$ & $-3$\\
$E_{j+1}$ & Cut-excluded (CISF) & $[C_j,E_{j+1},F_j]$ & $-3$\\
\hline
\end{tabular}
\caption{Normalized weight-three word coefficients in $[\kappa g^3]\mathcal{C}_{a\chi,3}$ after the complete branch and endpoint sum, in units of $\pi/(64H_*^3 Z_*^3 k_1 k_2 k_3 y_1 y_2 y_3)$ with cyclic $j=1,2,3$.}
\label{tab:rolling-triangle-coefficients}
\end{table}

As verified by a full-rank Jacobian check in Appendix~\ref{app:rolling-kinematics}, all sixteen letters remain distinct after imposing physical momentum conservation. Table~\ref{tab:rolling-triangle-coefficients} therefore establishes $d_C=1$ for all sixteen letters, so together with the twelve letters already present at degree zero,
the correlator through first order in $\kappa$ contains all
twenty-eight conformal wavefunction letters. Table~\ref{tab:rolling-degree-comparison} summarizes the sharp contrast between profile and propagator deformations.

\begin{table}[!htb]
\centering
\begin{tabular}{lccc}
\hline
Conformal mechanism & Letters & Profile $(d_W,d_C,\Delta)$
& Rolling $(d_W,d_C,\Delta)$\\
\hline
Reflection cancellation & $7$ & $(0,1,1)$ & $(0,1,1)$\\
Cut exclusion (CISF) & $9$ & $(0,\infty,\text{---})$ & $(0,1,1)$\\
\hline
\end{tabular}
\caption{First appearance of the sixteen missing triangle letters. Degrees count powers of $\alpha$ in the $\bar\mu_+^3$ profile sector and powers of $\kappa$ in the rolling-spectator model.}
\label{tab:rolling-degree-comparison}
\end{table}

\subsection{Delayed letters in the Goldstone exchange}
\label{sec:goldstone-delays}
\label{sec:models-and-observables}

In both spectator models, all sixteen target letters already existed in the conformal wavefunction ($d_W=0$). We now investigate the opposite situation, in which a letter does not exist at the undeformed point and is created only by inflationary mode corrections. Does the correlator acquire such a letter at the same order as the wavefunction, or does the contour sum delay it further?

To generate mode corrections directly in the clock sector, we allow the clock kinetic coefficient to evolve as a power of $\widehat{\tau}=-\eta/t_*$,
\begin{equation}
 S_{2,\pi}
 =
 \int \dd\eta\,\dd^3x\,
 a^2 A_{\pi *}\widehat{\tau}^{-h}
 \left[(\pi')^2 - (\boldsymbol{\nabla}\pi)^2\right],
 \qquad A_{\pi *}>0.
 \label{eq:models-clock-quadratic}
\end{equation}
On a slowly rolling background, $h$ measures how fast $\epsilon_H=-\dot H/H^2$ changes per e-fold. Here we treat $h$ as an independent effective-theory parameter, which also permits the finite value $h=-1$ studied in Section~\ref{sec:exact-goldstone-selection}. For $h>-3$, continuing powers of $\widehat{\tau}$ with the Bunch--Davies prescription and rotating $\eta=\ii t$ ($t>0$) yields the real normalized mode function and power spectrum
\begin{align}
 f_h(kt)
 &=
 \frac{2^{1-\nu}}{\Gamma(\nu)}(kt)^\nu K_\nu(kt),
 \qquad
 \nu = \frac{3+h}{2},
 \label{eq:models-clock-mode}\\
 P_h(k)
 &=
 \frac{2^h\Gamma((3+h)/2)^2 H_*^2}{\pi A_{\pi *} t_*^h k^{3+h}},
 \label{eq:models-spectrum}
\end{align}
which reduce to Eq.~\eqref{eq:models-clock-h0} at $h=0$. The Wick-rotation phases are collected separately in the contour coefficients.

We combine a cubic Goldstone self-interaction with the parity-odd quartic operator of Ref.~\cite{Cabass:2022rhr} (Eq.~(5.11)),
\begin{equation}
 \begin{aligned}
 \mathcal{L}_{3,U}
 &= -\frac{4}{3}aU(\pi')^3,
 \qquad
 \mathcal{L}_{4,\lambda}
 = \lambda a^{-5} Q_0,
 \\
 Q_0
 &=
 \pi'\epsilon_{ijk}
 (\partial_i\partial_\ell\pi)
 (\partial_\ell\partial_j\pi')
 (\partial_k\nabla^2\pi),
 \qquad
 \lambda = \lambda_*\widehat{\tau}^\alpha,
 \end{aligned}
 \label{eq:models-goldstone-interactions}
\end{equation}
where the single Levi--Civita tensor makes $Q_0$ parity odd. For the cubic coupling $U(\eta) = U_*\widehat{\tau}^{\beta_M}$, we compare three profiles, labeled by $M\in\{\mathrm{B},\mathrm{U},\mathrm{comp}\}$,
\begin{equation}
 U_{\mathrm{B}} = U_*\widehat{\tau}^{-\alpha},
 \qquad
 U_{\mathrm{U}} = U_*,
 \qquad
 U_{\mathrm{comp}} = U_*\widehat{\tau}^{-\alpha-h},
 \label{eq:models-distinct-profiles}
\end{equation}
with exponents $\beta_{\mathrm{B}}=-\alpha$, $\beta_{\mathrm{U}}=0$, and $\beta_{\mathrm{comp}}=-\alpha-h$. The balanced profile keeps the product $\lambda U$ constant, the compensated profile keeps $\lambda U/A_\pi$ constant against the evolving kinetic term $A_\pi=A_{\pi*}\widehat{\tau}^{-h}$, and the unbalanced profile keeps $U$ constant. These three choices yield different contour phases in the parity-odd exchange.

At tree level and order $\lambda_* U_*$, the five-point exchange joins one quartic and one cubic vertex. Split the five external legs into a quartic set $A$ and a cubic set $B$ with $|B|=2$, and write $\mathbf{q}_B=-\sum_{b\in B}\mathbf{k}_b$ and $y_B=|\mathbf{q}_B|$. Let $V_{4,A}(\eta)$ and $V_{3,B,M}(\eta')$ denote the Fourier-space vertices with $\lambda_*$ and $U_*$ stripped, summing all $24$ quartic and $6$ cubic leg assignments. Denoting by $K_\epsilon(k;\eta)$ the bulk-to-boundary contraction on branch $\epsilon=\pm 1$ (including the external power spectrum) and by $D_{\epsilon\epsilon'}(y_B;\eta,\eta')$ the internal bulk-to-bulk propagator, the coefficient of $\lambda_* U_*$ in the correlator is
\begin{equation}
 \begin{aligned}
 C_{5,M} ={}& -\operatorname{FP}_{\delta=0}
 \sum_{|B|=2}\sum_{\epsilon,\epsilon'=\pm 1} \epsilon\epsilon'
 \int_{\eta_0}^0 \dd\eta\,\dd\eta'\,
 (\mu_{\rm ref}^2\eta\eta')^\delta\\
 &\quad\times V_{4,A}(\eta)V_{3,B,M}(\eta')\left[
 D_{\epsilon\epsilon'}(y_B;\eta,\eta')
 \prod_{a\in A} K_\epsilon(k_a;\eta)
 \prod_{b\in B} K_{\epsilon'}(k_b;\eta')\right],
 \end{aligned}
 \label{eq:G-correlator-integral}
\end{equation}
where each time derivative acts on the contraction of its own field. Differentiating the full internal propagator $D_{\epsilon\epsilon'}$ automatically includes the local contact term once \cite{Chen:2017ryl}, and the prefactor $-\epsilon\epsilon'=(\ii\epsilon)(\ii\epsilon')$ comes from the two Lagrangian insertions.

Rotating the two times to positive values $t,u$ and expanding around $h=\alpha=0$ turns every term into an ordered integral of powers times exponentials. Writing $x_O=\sum_{a\in A}k_a$ and $x_E=\sum_{b\in B}k_b$, the direct propagator gives rates $(x_O-y_B, x_E+y_B)$ for $t<u$ and $(x_O+y_B, x_E-y_B)$ for $u<t$, while image terms and proper cuts give $(x_O+y_B, x_E+y_B)$ and the local contact has a single time with rate $K$.

Combining the scale factors $a^{-5}$ and $a$ with the time derivatives in $Q_0$ and $(\pi')^3$ and the polynomial factors from $f_0(kt)=(1+kt)\mathrm{e}^{-kt}$ yields positive integer powers $t^{7+j}u^2$ ($j=0,1,2$) for regular terms and $t^{9+j}$ for local contact terms. For a regular term with $t<u$ and twists $\mathbf{s}=(\alpha+\delta,\beta_M+\delta)$, the ordered integral is therefore a finite sum of shifted integrals $J_{(8+j,3),\mathbf{s}}(a,b)$ of Eq.~\eqref{eq:reduction-J-definition}, which the boundary recurrence~\eqref{eq:reduction-boundary-identity} reduces directly to the seeds $F_{2,\mathbf{s}}(a,b)$ and $F_{1,s_1+s_2}(a+b)$.

We track the five-leg folded letters $L_{\{1\}} = K-2k_1$ and $L_{\{1,2\}} = K-2k_1-2k_2$ of Eq.~\eqref{eq:mpl-complementary-letters}, which vanish in folded kinematic configurations where the energies in $R$ equal the sum of the remaining energies. First, let us determine the lowest order at which $L_R$ can appear in the wavefunction. A folded letter $L_R = K - 2\sum_{a\in R} k_a$ requires reversing the sign of the energy on each external leg in $R$. At $h=0$, every external mode decays as $\mathrm{e}^{-k_i t}$, so all external energies enter the rates with positive coefficients. At first order in $h$, however, the mode correction introduces a piece proportional to $\mathrm{e}^{k_i t}E_1(2k_i t)$. Writing $E_1(2k_i t)=\int_t^\infty \mathrm{e}^{-2k_i s}\,\dd s/s$ as in Eq.~\eqref{eq:ordered-E1-representation} shows that each corrected leg shifts the rate at the vertex by $-2k_i$ while adding an auxiliary time integral with rate $+2k_i$. Reversing $|R|$ energies therefore requires at least $O(h^{|R|})$.

This order is not yet enough to produce a symbol letter. Unlike the conformal cubic vertices with measure $\dd t/t$, the Goldstone derivative vertices carry positive integer powers of time. For the component carrying total rate $L_R$, reached by continuing around the corrected legs (Appendix~\ref{app:goldstone-wavefunction-certificate}), the integral over the overall time scale $T$ at fixed time difference therefore behaves as
\begin{equation}
 \int_0^\infty \dd T\, T^{11+\Lambda_M}\mathrm{e}^{-L_R T}
 =
 \Gamma(12+\Lambda_M)L_R^{-12-\Lambda_M},
 \qquad
 \Lambda_M = \alpha + \beta_M + \frac{7}{2}h.
 \label{eq:G-overall-time-scaling}
\end{equation}
When $\Lambda_M=0$, this yields only a rational pole $L_R^{-12}$ with no logarithm of $L_R$. Generating a logarithmic letter $\dd\log L_R$ requires expanding $L_R^{-\Lambda_M}$ by one additional order in the deformation parameters. Because the complementary subset $R^c$ gives the same physical letter with more reversals, taking the minimal count and including local contact terms yields the lower bounds $d_W\ge 2$ for $L_{\{1\}}$ and $d_W\ge 3$ for $L_{\{1,2\}}$.

These bounds are attained in the complete wavefunction. Extracting successive monodromies around the corrected-mode branch points and the folded divisor $L_R=0$ (detailed in Appendix~\ref{app:goldstone-wavefunction-certificate}) isolates the words $[k_1,-L_{\{1\}}]$ and $[k_2,k_1,-L_{\{1,2\}}]$, whose leading folded poles at degree $r+1$ ($r=|R|$) are
\begin{equation}
 \frac{(-1)^{r+1}11!}{2^r L_R^{12}}\,\mathcal{A}_R\, h^r \Lambda_M,
 \qquad r = 1,2.
 \label{eq:G-folded-principal-symbol}
\end{equation}
Here $\mathcal{A}_R$ is the reference flat-space exchange amplitude evaluated on $L_R=0$ in complexified physical kinematics, including mode normalizations and the local contact contribution. Its exchange-channel residue factorizes into the nonzero cubic and quartic on-shell vertices, whereas other partitions have distinct channel poles and the local term cannot cancel this residue. Since $\Lambda_M$ is nonzero for all three profiles, we obtain $d_W=2$ for $L_{\{1\}}$ and $d_W=3$ for $L_{\{1,2\}}$.

We now assemble the correlator. Writing $\phi_M = \frac{\pi}{2}(\alpha+\beta_M+h)$, rotating the connected five-point wavefunction coefficient to Euclidean time pulls out an overall continuation phase, $W_{5,M}(\mathbf{k}) = \mathrm{e}^{-\ii\phi_M} W_{5,M}^{\mathrm{E}}(\mathbf{k})$, leaving a real Euclidean integral $W_{5,M}^{\mathrm{E}}(\mathbf{k})$ that is odd under spatial momentum reversal. Adding $W_{5,M}(\mathbf{k})$ to its conjugate at reversed momenta in Eq.~\eqref{eq:W-Born-vertices} gives $\mathcal{R}_{5,M}(\mathbf{k}) = -2\ii\sin\phi_M\,W_{5,M}^{\mathrm{E}}(\mathbf{k})$, which enters the correlator multiplied by $\prod_{a=1}^5 P_h(k_a)$ \cite{Cabass:2022rhr,Thavanesan:2025kyc}. The factorized proper cuts are added separately, but at generic physical momenta they contain neither $L_{\{1\}}$, $L_{\{1,2\}}$, nor the total energy $K$.

The contour phase $\alpha+\beta_M+h$ equals $h$ for the balanced profile, $\alpha+h$ for the unbalanced profile, and zero identically for the compensated profile. Whenever this phase has a simple zero, the sine multiplies the regular kernels by one additional power of the deformation parameters \cite{Stefanyszyn:2023qov,Thavanesan:2025kyc}, delaying first appearance in the correlator to $d_C=3$ for $L_{\{1\}}$ and $d_C=4$ for $L_{\{1,2\}}$. For the compensated profile, the sine vanishes identically and $L_{\{1\}}$, $L_{\{1,2\}}$, and $K$ stay absent from the correlator at every finite order.

Restricting to a special direction in $(h,\alpha)$ can cancel a leading phase while leaving the wavefunction degree unchanged. Along $h=-u$, $\alpha=u$, the unbalanced phase $\alpha+h$ vanishes identically so $d_C=\infty$, whereas the balanced phase $h=-u$ retains its simple zero and keeps $(d_W,d_C)=(2,3)$ and $(3,4)$. Because $\Lambda_M$ remains nonzero on this line for every profile, all wavefunction degrees stay unchanged (Table~\ref{tab:G-degree-comparison}).

\begin{table}[!htb]
\centering
\begin{tabular}{llcc}
\hline
Expansion & Profile & $[L_{\{1\}}]$: $(d_W,d_C,\Delta)$
& $[L_{\{1,2\}}]$: $(d_W,d_C,\Delta)$\\
\hline
Generic $(h,\alpha)$ & Balanced & $(2,3,1)$ & $(3,4,1)$\\
 & Unbalanced & $(2,3,1)$ & $(3,4,1)$\\
 & Compensated & $(2,\infty,\text{---})$ & $(3,\infty,\text{---})$\\
$h=-\alpha$ & Balanced & $(2,3,1)$ & $(3,4,1)$\\
 & Unbalanced & $(2,\infty,\text{---})$ & $(3,\infty,\text{---})$\\
\hline
\end{tabular}
\caption{First appearance of the folded letters $L_{\{1\}}$ and $L_{\{1,2\}}$ in the complete tree-level Goldstone exchange at order $\lambda_* U_*$. On $h=-\alpha$, degrees count powers of $u$ with $h=-u$ and $\alpha=u$. A dash denotes undefined $\Delta$.}
\label{tab:G-degree-comparison}
\end{table}

\section{Geometric contributions at finite parameters}
\label{sec:exact-parameters}

Once the deformation parameters are kept finite, the time integrals need not remain polylogarithmic and symbol letters no longer capture their full analytic structure. Remarkably, the perturbative alphabet test and the finite-parameter geometry test can give opposite answers for the very same graph. In Table~\ref{tab:S-profile-alphabets}, for instance, the box letter $L_4$ already appears at degree zero in both the wavefunction and the correlator. Yet at $\alpha=1/4$, the contour phase $1+(-1)^4\mathrm{e}^{\ii\pi 4\alpha}$ vanishes and a relative K3 period present in the box wavefunction is excluded from the correlator. To analyze this phenomenon, we first show how algebraic periods emerge from the seed integrals in the simplest case, the spectator bubble. We then establish period exclusions in higher spectator cycles and in the Goldstone exchange. All loop statements remain at fixed spatial loop momentum.

\subsection{Projective seeds and surviving bubble periods}
\label{sec:exact-seed-scope}
\label{sec:exact-spectator-bubble}

The boundary reduction of Section~\ref{sec:interactions-to-symbols} never required the twists $\mathbf{s}$ to be small, so every ordered integral still reduces algebraically to the seeds $F_{n,\mathbf{s}}(\mathbf{a})$ at finite parameters. The underlying geometry becomes visible once we integrate out the overall time scale. Setting $t_n=\rho$ and $t_j=\rho x_j$ ($j=1,\ldots,n-1$) with $S=\sum_{j=1}^n s_j$ in a convergence domain yields the projective representation
\begin{equation}
 F_{n,\mathbf{s}}(\mathbf{a})
 =
 \Gamma(S)
 \int_{0<x_1<\cdots<x_{n-1}<1}
 \frac{\prod_{j=1}^{n-1} x_j^{s_j-1}\,\dd x_j}
 {\left(a_n + \sum_{j=1}^{n-1} a_j x_j\right)^S}.
 \label{eq:exact-projective-seed}
\end{equation}
For rational twists $\mathbf{s}$, a finite-cover change of variables turns the integrand into an algebraic differential form \cite{Nasrollahpoursamami:2016lhd,delaCruz:2019skx,Klausen:2019hrg,Chestnov:2022alh,Bloch:2013tra,Bloch:2014qca,Bloch:2016izu,Vanhove:2018mto,Klemm:2019dbm,Bonisch:2020qmm}. Integrating such a form over a closed cycle yields a period, while integrating over the ordered simplex yields a relative period obeying Picard--Fuchs differential equations whose inhomogeneous terms come from boundary integrals \cite{GriffithsPeriods1969}.

The spectator bubble provides the simplest concrete illustration. At $h=0$ and order $\bar\mu_+^2$, with $g=q+r$ and $b=k+g$ as in Section~\ref{sec:spectator-restoration}, Eq.~\eqref{eq:S-W-assembly} gives the exact correlator without expanding in $\alpha$,
\begin{equation}
 \begin{aligned}
 \widehat{C}_2(\alpha)
 &= 2\int_0^\infty \dd t\,\dd u\,(tu)^{\alpha-1}\mathrm{e}^{-k(t+u)}
 \left[\mathrm{e}^{-g(t+u)} - \cos(\pi\alpha)\mathrm{e}^{-g|t-u|}\right]\\
 &= 2\Gamma(\alpha)^2 b^{-2\alpha}
 - 4\cos(\pi\alpha) F_{2,(\alpha,\alpha)}(k-g,k+g).
 \end{aligned}
 \label{eq:exact-bubble-full-C}
\end{equation}
The first term comes from the factorized two-edge cut, while the second combines both time orderings of the uncut term. For generic physical momenta $g>k>0$, set $z_0=(g-k)/b\in(0,1)$. Applying Eq.~\eqref{eq:exact-projective-seed} gives $F_{2,(\alpha,\alpha)}(k-g,k+g) = \Gamma(2\alpha)b^{-2\alpha}\Phi_\alpha(z_0)/\alpha$, where $\Phi_\alpha(z)={}_2F_1(2\alpha,\alpha;1+\alpha;z)$. Using Gauss summation and gamma reflection for $0<\alpha<1/2$ \cite{NISTDLMF15} turns Eq.~\eqref{eq:exact-bubble-full-C} into
\begin{equation}
 \widehat{C}_2(\alpha)
 =
 \frac{4\cos(\pi\alpha)\Gamma(2\alpha)}{\alpha b^{2\alpha}}
 \bigl[\Phi_\alpha(1) - \Phi_\alpha(z_0)\bigr].
 \label{eq:exact-bubble-difference}
\end{equation}
Thus the factorized cut supplies only the constant $\Phi_\alpha(1)$, while the energy-dependent hypergeometric function $\Phi_\alpha(z_0)$ survives in the correlator.

To expose the algebraic curves explicitly, set $\alpha=1/m$ with $x^m=z_0$ and define $\mathcal{A}_m(x) = \int_0^x \dd u\,(1-u^m)^{-2/m} = x\Phi_{1/m}(x^m)$. Up to a nonzero algebraic prefactor, the correlator is $x\mathcal{A}_m(1) - \mathcal{A}_m(x)$ with $\mathcal{A}_m(1)=B(1/m,1-2/m)/m$. For $m=4$ and $m=5$, the differential $\dd\mathcal{A}_m$ lives on an elliptic curve and a genus-two curve,
\begin{equation}
 \boxed{\begin{aligned}
 m=4:\quad &Y^2 = 1-x^4,
 &\dd\mathcal{A}_4 &= \frac{\dd x}{Y},\\
 m=5:\quad &V^2 = 1-4U^5,
 &\dd\mathcal{A}_5 &= \frac{\dd U}{V},
 \end{aligned}}
 \label{eq:bubble-geometries}
\end{equation}
where for $m=5$ the map $U=-x/y^2$, $V=-(1+x^5)/(1-x^5)$ carries $\dd x/y^2$ on the genus-six cover $y^5=1-x^5$ to the holomorphic one-form $\dd U/V$.

Differentiating the correlator gives $\mathcal{A}_m(1)\dd x - \dd\mathcal{A}_m$, whose first term is exact and integrates to zero around any closed cycle. Its closed-cycle periods therefore coincide with those of $-\dd\mathcal{A}_m$. On $Y^2=1-x^4$, the cycle running from $-1$ to $1$ and back on the other sheet yields $B(1/4,1/2)$. On $V^2=1-4U^5$, the cycle from $4^{-1/5}$ to $4^{-1/5}\xi_5$ ($\xi_5=\mathrm{e}^{2\pi\ii/5}$) through zero and back yields $2(\xi_5-1)4^{-1/5}B(1/5,1/2)/5$. Both nonzero periods survive in the bubble correlator as well as the wavefunction (Table~\ref{tab:bubble-exact-periods}), and Appendix~\ref{app:bubble-genus-two} proves that the genus-two period is genuinely non-elliptic.

\begin{table}[htbp]
\centering
\begin{tabular}{lccc}
\hline
Profile & Geometry & Wavefunction & Correlator\\
\hline
$\alpha=1/4$ & Elliptic curve & Present & Present\\
$\alpha=1/5$ & Genus-two curve & Present & Present\\
\hline
\end{tabular}
\caption{Periods of the differentials in Eq.~\eqref{eq:bubble-geometries} in the complete spectator bubble at $\bar\mu_+^2$, $h=0$, before spatial loop integration.}
\label{tab:bubble-exact-periods}
\end{table}

\subsection{Period exclusion in spectator loop graphs}
\label{sec:exact-cycle-selection}

In the bubble, the uncut phase factor $\cos(\pi\alpha)$ is nonzero for $0<\alpha<1/2$, so the uncut periods survive. In larger spectator cycles ($N=3,4,5$ at $h=0$ and order $\bar\mu_+^N$), the complete sums contain one triangle, three labeled boxes, and twelve labeled pentagons, assembled by Eqs.~\eqref{eq:S-W-assembly} and~\eqref{eq:S-physical-normalization}. Recall from Section~\ref{sec:spectator-restoration} that the uncut correlator term carries $c_\varnothing(\alpha)=2\cos[\pi N(1-\alpha)/2]$, whose ratio to the wavefunction phase is
\begin{equation}
 R_N(\alpha) = \frac{c_\varnothing(\alpha)}{p_N(\alpha)}
 = 1 + (-1)^N \mathrm{e}^{\ii\pi N\alpha},
 \qquad
 R_N\big|_{\alpha=r/N} = 1 + (-1)^{N+r}.
 \label{eq:cycles-response-ratio}
\end{equation}
For coprime integers $1\le r<N$, $R_N$ equals $2$ when $N+r$ is even and vanishes when $N+r$ is odd, namely at $(N,\alpha)=(3,2/3)$, $(4,1/4)$, $(4,3/4)$, $(5,2/5)$, and $(5,4/5)$. Because $\alpha>0$, all time integrals converge with no endpoint poles to compensate the zero, so only proper cuts survive in the correlator at these five profiles.

Even when the uncut term drops out directly, one may ask whether its relative integral can still be reconstructed from the surviving cut functions by taking energy derivatives or forming algebraic combinations. To make this exclusion test precise, let $\mathscr{P}_C$ denote the differential field generated by all solution branches of the correlator differential systems, including inhomogeneous solutions. We close $\mathscr{P}_C$ under analytic continuation, energy derivatives, rational operations, algebraic kinematic prefactors, and the energy-independent constants shared with the wavefunction. Allowing finite algebraic extensions as well defines $\mathscr{P}_C^{\mathrm{alg}}$. A wavefunction contribution $I_*$ is excluded from the correlator if $I_*\ne 0$ and $I_*\notin\mathscr{P}_C^{\mathrm{alg}}$.

Monodromy provides a direct way to prove exclusion. Working on a finite cover where algebraic prefactors are single-valued, suppose continuation along a closed loop in energy space leaves every function in $\mathscr{P}_C$ invariant while shifting $I_*$ by a nonzero invariant period $\Pi_*$,
\begin{equation}
 \mathcal{M}I_* = I_* + \Pi_*,
 \qquad
 \mathcal{M}\Pi_* = \Pi_*,
 \qquad
 \mathcal{M}f = f
 \quad\text{for all } f\in\mathscr{P}_C.
 \label{eq:exact-monodromy-criterion}
\end{equation}
Repeating the loop generates infinitely many distinct branches $I_* + n\Pi_*$ ($n\in\mathbb{Z}$). Because an element algebraic over $\mathscr{P}_C$ has only finitely many branches, Eq.~\eqref{eq:exact-monodromy-criterion} implies $I_*\notin\mathscr{P}_C^{\mathrm{alg}}$.

To identify a clean wavefunction relative period $I_*$ associated with the uncut sector, label the cycle vertices $0,\ldots,m$ ($m=N-1$) and put $q_j = |\boldsymbol{\ell}+\sum_{a=0}^{j-1}\mathbf{k}_a|$ with $q_N=q_0$. In orderings where vertex $0$ is latest, its exponential rate is $\lambda_0 = k_0+q_0+q_1$. Analytically continuing around $\lambda_0=0$ therefore isolates the terms with vertex $0$ last, leaving an $m$-time ordered integral along the remaining path. Choosing the all-direct path with negative end shifts $-q_1$ and $-q_0$ and ordering $t_1<\cdots<t_m$ gives rates
\begin{equation}
 a_j^- = k_j + q_j - q_{j+1} - 2q_1\delta_{j1},
 \qquad
 L^- = \sum_{j=1}^m k_j - q_0 - q_1.
\end{equation}
Explicitly, at $\alpha=r/N$ this relative integral is the path seed
\begin{equation}
 I_* = F_{m,\alpha\mathbf 1}(a_1^-,\ldots,a_m^-)
 = N^{m-1}\Gamma(m\alpha)
 \int_{0<u_1<\cdots<u_{m-1}<1}
 \frac{\prod_{j=1}^{m-1}u_j^{\,r-1}\,\dd u_j}
 {\bigl(a_m^-+\sum_{j=1}^{m-1}a_j^-u_j^N\bigr)^{m\alpha}},
 \label{eq:cycles-Istar}
\end{equation}
up to nonzero prefactors ($p_N\mathcal{N}_G$, $\Gamma(\alpha)$, and the continuation factor $(\mathrm{e}^{-2\pi\ii\alpha}-1)\lambda_0^{-\alpha}$; Appendix~\ref{app:cycle-monodromy-proof}), which are constants or algebraic and do not affect the exclusion test.
Setting $x_j=(U_j/Z)^N$ ($j=1,\ldots,N-2$) and $Y^N = \sum_{j=1}^{N-2} a_j^- U_j^N + a_{N-1}^- Z^N$ in the projective seed~\eqref{eq:exact-projective-seed} identifies this relative integral $I_*$ with a Griffiths residue form on a smooth Fermat hypersurface in $\mathbb{P}^{N-1}$,
\begin{equation}
 \boxed{\begin{gathered}
 X_N = \{f_N=0\}\subset\mathbb{P}^{N-1},
 \qquad
 f_N = Y^N - \sum_{j=1}^{N-2} a_j^- U_j^N - a_{N-1}^- Z^N,\\
 \operatorname{Res}_{X_N}
 \frac{(Y U_1\cdots U_{N-2} Z)^{r-1}\Omega}{f_N^r}
 \ \in H_{\mathrm{prim}}^{N-r-1,\,r-1}(X_N),\\
 N=3:\ \text{elliptic},\quad
 N=4:\ \text{quartic K3 surface},\quad
 N=5:\ \text{quintic Calabi--Yau threefold},
 \end{gathered}}
 \label{eq:cycles-Fermat-variety}
\end{equation}
where $\Omega$ denotes the canonical projective volume form on $\mathbb{P}^{N-1}$. Rescaling $U_j\mapsto (a_j^-)^{-1/N}U_j$ and $Z\mapsto (a_{N-1}^-)^{-1/N}Z$ maps $X_N$ to a fixed Fermat variety and transfers all energy dependence into the relative integration boundary.

Successive Pochhammer continuations around the adjacent-time boundary divisors close the open simplex into a compact cycle and shift the relative integral $I_*$ by the compact-cycle monodromy increment
\begin{equation}
 \Pi_* = c_N(\mathbf a^-)\prod_{j=1}^{m-1}
 \left(1-\mathrm{e}^{2\pi\ii j\alpha}\right)
 \left(1-\mathrm{e}^{-2\pi\ii(j+1)\alpha}\right)
 B\!\left(j\alpha,\,1-(j+1)\alpha\right),
 \label{eq:cycles-monodromy-certificate}
\end{equation}
where $c_N(\mathbf a^-)$ is a nonzero algebraic prefactor (Appendix~\ref{app:cycle-monodromy-proof}). This increment is nonzero at all coprime values $\alpha=r/N$. Because the rescaling fixes the Fermat variety, $\Pi_*$ itself is an algebraic prefactor times an energy-independent constant and already lies in $\mathscr{P}_C^{\mathrm{alg}}$. The object tested for exclusion is therefore the incomplete relative integral $I_*$. Moreover, the nested sequence of boundary divisors uniquely fixes the ordering and labeled graph, so no competing term in the complete wavefunction can cancel this variation (proved in Appendix~\ref{app:cycle-monodromy-proof}).

Why is the relative integral $I_*$ excluded from $\mathscr{P}_C^{\mathrm{alg}}$ whenever $R_N=0$? Look at the singular loci of the surviving proper cuts. Every proper cut isolating vertex $0$ flips the two boundary edges from direct to image, replacing
\begin{equation}
 L^- = \sum_{j=1}^m k_j - q_0 - q_1
 \qquad\text{by}\qquad
 L^+ = \sum_{j=1}^m k_j + q_0 + q_1.
\end{equation}
Consequently, no proper-cut differential system is singular at $L^-=0$. As constructed explicitly in Appendix~\ref{app:cycle-monodromy-proof}, the divisor $L^-=0$ can be encircled within physical momentum-conserving kinematics while every proper-cut rate stays nonzero. The nested monodromy therefore leaves every function in $\mathscr{P}_C$ invariant while shifting $I_*$ by the nonzero compact increment $\Pi_*$ of Eq.~\eqref{eq:cycles-monodromy-certificate}. By Eq.~\eqref{eq:exact-monodromy-criterion}, $I_*$ lies outside $\mathscr{P}_C^{\mathrm{alg}}$ at all five zeros of $R_N$ (Table~\ref{tab:cycles-exact-selection}).

\begin{table}[htbp]
\centering
\begin{tabular}{llccc}
\hline
Complete sum & Geometry & $\alpha$ & Hodge type & Relative integral $I_*$ in $C$\\
\hline
Triangle & Elliptic & $1/3$ & $H^{1,0}$ & Present ($R_N=2$)\\
 & & $2/3$ & $H^{0,1}$ & Excluded ($R_N=0$)\\
Three boxes & Quartic K3 & $1/4$ & $H^{2,0}$ & Excluded ($R_N=0$)\\
 & & $3/4$ & $H^{0,2}$ & Excluded ($R_N=0$)\\
Twelve pentagons & Quintic CY & $1/5$ & $H^{3,0}$ & Present ($R_N=2$)\\
 & & $2/5$ & $H^{2,1}$ & Excluded ($R_N=0$)\\
 & & $3/5$ & $H^{1,2}$ & Present ($R_N=2$)\\
 & & $4/5$ & $H^{0,3}$ & Excluded ($R_N=0$)\\
\hline
\end{tabular}
\caption{Survival and exclusion of the relative integral $I_*$ associated with the Griffiths residue class in Eq.~\eqref{eq:cycles-Fermat-variety} on the negative-shift path $\mathbf{a}^-$ at order $\bar\mu_+^N$. Each $I_*$ is nonzero in the complete wavefunction, and exclusion is from $\mathscr{P}_C^{\mathrm{alg}}$.}
\label{tab:cycles-exact-selection}
\end{table}

Crucially, this exclusion does not erase the algebraic variety as a whole from the correlator. Cutting the two edges incident on vertex $0$ shifts the two end rates positively by $2q_1$ and $2q_0$, moving the integration boundary from $L^-=0$ to $L^+=0$ on the exact same Fermat variety $X_N$. Applying the same nested continuation around $L^+=0$ isolates this two-edge cut alone, and its branch coefficient $2\cos[\pi(1-\alpha)(N-2)/2]$ is nonzero at all five excluded profiles. The correlator therefore excludes a specific relative period while retaining another relative period of the same elliptic, K3, or Calabi--Yau variety.

\subsection{Geometric selection in the Goldstone exchange}
\label{sec:exact-goldstone-selection}

The Goldstone five-point exchange of Section~\ref{sec:goldstone-delays} exhibits a different finite-parameter exclusion, driven not by a missing singular locus but by an inhomogeneous elliptic equation. Here the tested wavefunction contribution $I_*$ is the selected soft coefficient containing $\Upsilon(z)$ below. Because it shares all its singular loci with the elliptic periods of the proper cuts, any continuation shifts it only by homogeneous solutions that already lie in $\mathscr{P}_C$, so the monodromy criterion~\eqref{eq:exact-monodromy-criterion} cannot separate it; we instead use a differential Galois argument, and use monodromy only to show that this contribution survives in the complete wavefunction. At $h=-1$ and $\alpha=1$, the rotated time integrals converge directly away from singular kinematic loci. In units $H_*=A_{\pi*}=t_*=1$, Eq.~\eqref{eq:models-clock-mode} gives the Euclidean modes $f_{-1}(kt)=ktK_1(kt)$ and $\partial_t f_{-1}(kt)=-k^2 t K_0(kt)$, and the internal propagator is $G_{E,-1}(y_B;t,u)=\frac{1}{2}tu\,I_1(y_B t_<)K_1(y_B t_>)$, whose full double derivative includes the local contact term $\frac{1}{2}t\delta(t-u)$ once \cite{Chen:2017ryl}.

At this point, the unbalanced and balanced profiles sit at opposite extremes. For the unbalanced profile ($\beta_{\mathrm{U}}=0$), the contour phase $\alpha+h$ vanishes, so the branch sum cancels the entire connected five-point wavefunction contribution, including its local contact term, leaving only proper cuts in the correlator. For the balanced profile ($\beta_{\mathrm{B}}=-1$), the proper cuts vanish instead because their cubic factor carries $\cos(\pi\beta_{\mathrm{B}}/2)=0$, giving $C_{5,\mathrm{B}}=2\prod_a P_{-1}(k_a)W_{5,\mathrm{B}}$ so that the full wavefunction survives. We now test whether the proper cuts of the unbalanced correlator can reconstruct the cancelled wavefunction contribution.

To isolate a single exchange channel cleanly, we complexify the momentum-conserving kinematics and take four external energies soft ($k_1^2,\ldots,k_4^2\to 0$) while keeping the spatial vectors finite and the fifth energy hard ($k_5=k\ne 0$). Because a soft mode expands as $f_{-1}(mt)=1+\frac{1}{2}m^2 t^2\log m+\cdots$, extracting the coefficient of $k_1^2 k_2^2 k_4^2\log k_1\log k_2\log k_4$ at zeroth order in $k_3^2$ strips off the soft Bessel functions and collapses every contributing exchange channel to single-variable two-time Bessel integrals,
\begin{equation}
 \mathcal{B}_{n,m}(k,q)
 =
 \int_0^\infty\!\!\int_0^\infty \dd t\,\dd u\,
 t^n u^m K_0(ku)I_0(qt_<)K_0(qt_>).
 \label{eq:exact-G-Bnm}
\end{equation}
The full channel decomposition and its reduction to ordered seeds are given in Appendix~\ref{app:goldstone-finite-proof}.

On the \emph{wavefunction} side, already the single $123|45$ channel, which enters through $\mathcal{B}_{8,2}(k,q_{45})$, exposes the obstruction. Writing $z=q^2/k^2$ and $\theta=z\partial_z$, the Bessel Green-function equation and Mellin integrals of $K_\nu$ \cite{NISTDLMF1043} decompose $\mathcal{B}_{8,2}(k,q)$ explicitly as
\begin{equation}
 \mathcal{B}_{8,2}(k,q)
 =
 \frac{2^8\Gamma(\tfrac{9}{2})^2\Gamma(\tfrac{3}{2})^2}{k^{12}}
 z^{-9/2}\,{}_2F_1\!\left(\tfrac{3}{2},\tfrac{3}{2};1;z\right)
 -
 \frac{2^{10}(5!)^2}{81\,k^{12}}\,\Upsilon(z),
 \label{eq:exact-G-B82-decomp}
\end{equation}
where $\Upsilon(z)$ solves an inhomogeneous Legendre-type elliptic equation,
\begin{equation}
 \boxed{\begin{gathered}
 E_z:\quad Y^2 = X(1-X)(1-zX),
 \qquad \omega = \frac{\dd X}{Y},\\
 \Upsilon(z) = {}_3F_2\!\left(1,6,6;\tfrac{11}{2},\tfrac{11}{2};z\right),\\
 \left[\left(\theta+\tfrac{9}{2}\right)^2 - z(\theta+6)^2\right]\Upsilon = \frac{81}{4}.
 \end{gathered}}
 \label{eq:exact-G-inhomogeneous}
\end{equation}
The first term in Eq.~\eqref{eq:exact-G-B82-decomp} is a homogeneous solution of this operator, related by integer shifts to the periods $\oint\omega$ of the elliptic curve $E_z$, whereas $\Upsilon(z)$ carries the nonzero constant source $81/4$ on the right-hand side.

This constant source cannot be removed by any algebraic shift. Any rational particular solution of Eq.~\eqref{eq:exact-G-inhomogeneous} would have the form $A/(1-z)^2 + B/(1-z)$. Multiplying Eq.~\eqref{eq:exact-G-inhomogeneous} by $(1-z)^2$ and matching the $z^2$ and $z$ coefficients fixes $B=81/100$ and $A=243/1280$, whereas the constant term requires $A+B=1$ in contradiction with $A+B=6399/6400$. If an algebraic particular solution existed, its normalized trace would commute with the differential operator and produce a rational particular solution. Equation~\eqref{eq:exact-G-inhomogeneous} is therefore a nonsplit extension of the homogeneous elliptic period system. On the initial sheet, the two terms in Eq.~\eqref{eq:exact-G-B82-decomp} cancel their singularities at $z=1$, so $\mathcal{B}_{8,2}(k,q)$ is holomorphic there. Continuing first counterclockwise around $q_{45}^2=0$ ($M_0$) and then around $q_{45}^2=k^2$ ($M_1$) exposes the nonzero double variation $(M_1-1)(M_0-1)\mathcal{B}_{8,2}$ from the first term alone. Every other exchange channel and the local term remain holomorphic at $q_{45}^2=k^2$ on every continued sheet and are annihilated by $M_1-1$, as verified along an explicit momentum-space path in Appendix~\ref{app:goldstone-finite-proof}. This inhomogeneous contribution is thus genuinely nonzero in the complete wavefunction.

On the \emph{correlator} side, each proper-cut factor of the unbalanced correlator is built from single-time Bessel moments,
\begin{equation}
 M_\lambda
 =
 \int_0^\infty t^{\lambda-1}\prod_{i=1}^n K_0(m_i t)\,\dd t.
 \label{eq:exact-G-cut-moment}
\end{equation}
In the soft expansion, their differential equations reduce to finite self-extensions of homogeneous Legendre elliptic systems, as derived explicitly in Appendix~\ref{app:goldstone-finite-proof}. The differential Galois group $G$ of the proper-cut field $\mathscr{L}$ therefore contains a central involution $\iota$. It acts as $-1$ on every homogeneous elliptic solution module and its self-extensions, while fixing elementary components and algebraic kinematic functions.

In Eq.~\eqref{eq:exact-G-inhomogeneous}, by contrast, the elliptic differential operator $L$ maps $\Upsilon(z)$ to the invariant constant $81/4$. Suppose that $\mathscr{L}$ contained a solution $y$ of $Ly=81/4$, and set $y_+=(y+\iota y)/2$. Because $\iota$ commutes with $L$ and fixes $81/4$, $y_+$ also solves $Ly_+=81/4$. For every Galois automorphism $g\in G$, the difference $gy_+-y_+$ lies in the homogeneous elliptic module $V=\ker L$, where $\iota=-1$, yet centrality of $\iota$ keeps $gy_+-y_+$ invariant under $\iota$. Hence $gy_+-y_+\in V\cap\mathscr{L}^\iota=\{0\}$, so $y_+$ is fixed by all of $G$ and is algebraic over the kinematic base field. Taking its normalized trace would then yield a rational particular solution of Eq.~\eqref{eq:exact-G-inhomogeneous}, contradicting the calculation above. The unbalanced correlator therefore retains ordinary elliptic periods through its proper cuts, yet cannot reconstruct the inhomogeneous wavefunction contribution $\Upsilon(z)$ (Table~\ref{tab:exact-G-period-comparison}). The complete differential Galois proof, including the passage from individual channels to the full soft coefficient, is given in Appendix~\ref{app:goldstone-finite-proof}.

\begin{table}[htbp]
\centering
\begin{tabular}{@{}>{\raggedright\arraybackslash}p{0.27\linewidth}
>{\raggedright\arraybackslash}p{0.42\linewidth}
>{\raggedright\arraybackslash}p{0.23\linewidth}@{}}
\hline
Contribution & System for soft coefficients & Unbalanced correlator\\
\hline
Periods in proper cuts & Homogeneous elliptic systems and logarithmic extensions & Present\\
Selected wavefunction contribution & Inhomogeneous elliptic equation~\eqref{eq:exact-G-inhomogeneous} & Excluded\\
\hline
\end{tabular}
\caption{Finite-parameter Goldstone comparison at order $\lambda_* U_*$ with $h=-1$, $\alpha=1$, and $\beta_{\mathrm{U}}=0$. The balanced correlator retains the full wavefunction coefficient, whereas the unbalanced correlator retains ordinary elliptic periods in its proper cuts but excludes $\Upsilon(z)$ from $\mathscr{P}_C^{\mathrm{alg}}$.}
\label{tab:exact-G-period-comparison}
\end{table}

\section{Conclusion}
\label{sec:conclusion}

Equal-time cosmological correlators can be much simpler than the wavefunction coefficients from which they are assembled. Yet this simplicity is neither a fragile accident of exact conformal symmetry nor a blanket removal of entire function classes. Reducing time-ordered integrals to a common family of seed integrals, while keeping contour weights and physical momentum relations explicit, lets us trace how each mechanism responds to inflationary time evolution.

In the conformally coupled cubic triangle, sixteen wavefunction symbol letters disappear from the correlator for two distinct reasons. Nine are excluded by the in--in graph-cut restriction (CISF), whereas seven arise in allowed all-direct terms and cancel under time reflection. Inflationary evolution separates these two mechanisms directly. Time-dependent interaction profiles lift the reflection cancellation and restore the seven cancelled letters at first order, while leaving the nine cut exclusions intact to every finite order. When the internal spectator mode also evolves, the propagator acquires a same-branch image term and all sixteen letters return at first order in the one-loop integrand.

The same contour-phase structure governs both newly generated letters and finite-parameter geometries. In the parity-odd Goldstone five-point exchange, the contour sine delays deformation-born folded letters from orders $2$ and $3$ in the wavefunction to orders $3$ and $4$ in the correlator. For a compensated profile, the phase vanishes identically and these letters stay absent at every finite order. At finite deformation parameters, vanishing contour phases exclude selected relative periods of elliptic curves, K3 surfaces, and Calabi--Yau threefolds in spectator cycles, while leaving other periods of the same varieties intact in the proper cuts. In the unbalanced Goldstone exchange, the proper cuts retain ordinary elliptic periods but cannot reconstruct an additional inhomogeneous elliptic contribution present in the wavefunction.

Two extensions follow naturally from this work. First, our one-loop spectator results are established at fixed spatial loop momentum. Carrying the analysis through the spatial loop integration will determine which cut exclusions and period selections survive in fully integrated correlators. Second, extending the Goldstone exchange beyond the decoupling limit to include gravitational mixing and the nonlinear conversion to $\zeta$ will test how contour delays act in complete inflationary observables. Both directions probe the same physical question: which analytic structures of the wavefunction survive the full assembly of the correlator.

\acknowledgments

We thank Rodrigo Gonzalez Quaglia for helpful comments on the draft.
Yang Li also thanks Laurentiu Rodina, Yael Shadmi, Yotam Soreq,
Ofri Telem, Binyamin Vilk, and Zhi-zhen Wang for collaboration
on other projects and for valuable discussions.

Yang Li is supported by a Technion fellowship.
Yingxuan Xu is supported by the Deutsche Forschungsgemeinschaft
(DFG, German Research Foundation) through TRR~257
(project number 396021762).

We used GPT-6 (OpenAI) and Claude Fable 5.2 (Anthropic) to assist with
analytical calculations, the development of computational scripts,
and manuscript preparation. We reviewed and edited the resulting
material and take full responsibility for the scientific content
of the paper.

The calculation scripts and supporting data used in this work are available on
\href{https://github.com/leey0342-dotcom/simpcorr-calculations/tree/main/simpcorr-calculations}%
{GitHub~\faGithub}.

\appendix

\section{Normalized GKZ derivation and explicit seed reductions}
\label{app:gkz-details}

This appendix collects the Euler--GKZ derivation underlying the boundary recurrence of Section~\ref{sec:interactions-to-symbols}, together with explicit two-time reductions and the Laurent expansion of the two-time seed.

\subsection{Euler representation and normalized GKZ relations}

In the conformally coupled cubic triangle, every integrated vertex carries the logarithmic measure $\dd\tau/\tau$ with no polynomial factor, so every ordered integral already has zero integer indices $\mathbf{p}=\mathbf{0}$ and equal regulator twists $s_j=\delta$. Extra integer powers generated by rate derivatives or inflationary interactions are reduced back to this zero-index seed family $F_{n,\mathbf{s}}=J_{\mathbf{0},\mathbf{s}}$.

To expose the underlying GKZ system, set $\gamma_j = 1 - p_j - s_j$ and Laplace-transform each time power in Eq.~\eqref{eq:reduction-J-definition}. Carrying out the ordered gap integrations over $u_1=\tau_1$ and $u_j=\tau_j-\tau_{j-1}$ yields the Euler representation
\begin{equation}
 \begin{aligned}
 J_{\mathbf{p},\mathbf{s}}(\mathbf{a})
 &=
 \frac{I_{\boldsymbol{\gamma}}(\mathbf{Z})}
      {\prod_{j=1}^n\Gamma(\gamma_j)},\\
 I_{\boldsymbol{\gamma}}(\mathbf{Z})
 &=
 \int_{q_j>0}
 \prod_{j=1}^n
 \dd q_j\,q_j^{\gamma_j-1}
 \prod_{i=1}^n
 \left(Z_i + \sum_{j=i}^n q_j\right)^{-1},
 \qquad Z_i = \sum_{j=i}^n a_j.
 \end{aligned}
 \label{eq:reduction-Euler-lift}
\end{equation}
A common domain of convergence is $0<\operatorname{Re}(p_j+s_j)<1$ with $\operatorname{Re}Z_i>0$. Because the gamma normalization factors change under integer shifts, they must be retained when converting Euler identities back into relations for $J_{\mathbf{p},\mathbf{s}}$. For the three-time triangle seed, Eq.~\eqref{eq:reduction-Euler-lift} becomes
\begin{equation}
 J_{\mathbf{0},\mathbf{s}}(\mathbf{a})
 =
 \frac{1}{\prod_{j=1}^3\Gamma(1-s_j)}
 \int_{q_j>0}
 \frac{\prod_{j=1}^3 \dd q_j\,q_j^{-s_j}}
 {(K+q_1+q_2+q_3)(Z_2+q_2+q_3)(Z_3+q_3)},
 \label{eq:reduction-triangle-Euler}
\end{equation}
where $K=Z_1$, $Z_2=a_2+a_3$, and $Z_3=a_3$.

Temporarily assigning independent coefficients to each denominator, $P_i = z_{i0} + \sum_{j=i}^n z_{ij} q_j$, defines a Cayley matrix $\mathcal{A}$ recording the denominator membership and monomial exponents of each term. The ordered integral is recovered at $z_{i0}=Z_i$ and $z_{ij}=1$. The Euler and toric equations read \cite{Gelfand:1990bua,Grimm:2025zhv}
\begin{equation}
 \left(\sum_\ell \mathcal{A}_{r\ell} z_\ell\partial_{z_\ell} + \nu_r\right)I = 0,
 \qquad
 \left(\partial^{\mathbf{u}_+} - \partial^{\mathbf{u}_-}\right)I = 0,
 \quad \mathcal{A}\mathbf{u} = 0,
 \label{eq:reduction-GKZ-system}
\end{equation}
with $\boldsymbol{\nu}=(\mathbf{1},\boldsymbol{\gamma})$ and integer kernel vectors $\mathbf{u}=\mathbf{u}_+-\mathbf{u}_-$. The reduction uses the resonance in the unit denominator exponents while keeping the twists generic; related reduction operators for Feynman integrals are discussed in Ref.~\cite{Britto:2026qjn}.

The one-endpoint triangle sector provides the smallest explicit example. For its direct term with ordering $12$, set $a=A-y$ and $b=B+y$, so $Z_1=A+B$ and $Z_2=B+y$. The two denominators are $P_R = z_{R0} + z_{R1}q_1 + z_{R2}q_2$ and $P_S = z_{S0} + z_{S2}q_2$. In column order $(R0,R1,R2,S0,S2)$,
\begin{equation}
 \mathcal{A} =
 \begin{pmatrix}
 1&1&1&0&0\\
 0&0&0&1&1\\
 0&1&0&0&0\\
 0&0&1&0&1
 \end{pmatrix},
 \qquad
 \boldsymbol{\nu} = (1,1,\gamma_1,\gamma_2)^T,
 \qquad
 \Box = \partial_{z_{R0}}\partial_{z_{S2}} - \partial_{z_{R2}}\partial_{z_{S0}}.
 \label{eq:reduction-two-site-GKZ}
\end{equation}
Because every monomial of $P_S$ also appears in $P_R$, this inclusion yields the first-order reduction operator \cite{Grimm:2025zhv}
\begin{equation}
 \widetilde{Q}_S = z_{S0}\partial_{z_{R0}} + z_{S2}\partial_{z_{R2}},
 \qquad
 Q_S = Z_2(\partial_{Z_1}+\partial_{Z_2}) + 1 - \gamma_2.
 \label{eq:reduction-Q-operator}
\end{equation}
Eliminating derivatives with respect to auxiliary coefficients via the Euler equations and restricting back to the ordered-integral values removes $P_S$,
\begin{equation}
 Q_S I_{RS} = \partial_{Z_1} I_R,
 \qquad
 I_R = \int_{q_1,q_2>0}
 \frac{\dd q_1\,\dd q_2\,q_1^{\gamma_1-1}q_2^{\gamma_2-1}}{Z_1+q_1+q_2},
 \label{eq:reduction-tube-removal}
\end{equation}
valid for $\operatorname{Re}\gamma_1,\operatorname{Re}\gamma_2>0$ and $\operatorname{Re}(\gamma_1+\gamma_2)<1$. Restoring the gamma normalization and setting $Z_1=a+b$, $Z_2=b$ yields
\begin{equation}
 (b\partial_b + p_2 + s_2) J_{(p_1,p_2),(s_1,s_2)}(a,b)
 = -J^{(1)}_{p_1+p_2,s_1+s_2}(a+b),
 \label{eq:reduction-normalized-Q}
\end{equation}
where $J^{(1)}_{p,s}(z)=\Gamma(p+s)z^{-(p+s)}$. Using Eq.~\eqref{eq:reduction-rate-shift} and shifting $p_2\to p_2-1$ gives the algebraic two-time reduction for $p_2>0$,
\begin{equation}
 J_{(p_1,p_2),(s_1,s_2)}(a,b)
 =
 \frac{p_2-1+s_2}{b}J_{(p_1,p_2-1),(s_1,s_2)}(a,b)
 + \frac{1}{b}J^{(1)}_{p_1+p_2-1,s_1+s_2}(a+b).
 \label{eq:reduction-two-time-algebraic}
\end{equation}
For the conformal triangle block ($p_1=p_2=0$, $s_1=s_2=\delta$), this specializes to
\begin{align}
 (b\partial_b+\delta)J_{(0,0),(\delta,\delta)}(a,b)
 &= -J^{(1)}_{0,2\delta}(a+b),
 \label{eq:reduction-triangle-Q}\\
 J_{(0,1),(\delta,\delta)}(a,b)
 &= \frac{\delta}{b}J_{(0,0),(\delta,\delta)}(a,b)
 + \frac{1}{b}J^{(1)}_{0,2\delta}(a+b).
 \label{eq:reduction-triangle-algebraic}
\end{align}

\subsection{An explicit two-step integer reduction}

Differentiating a two-time seed once in each rate produces $\partial_a\partial_b F_{2,(s_1,s_2)} = J_{(1,1),(s_1,s_2)}$. With $S=s_1+s_2$ and $F_2=F_{2,(s_1,s_2)}(a,b)$, two applications of Eq.~\eqref{eq:reduction-boundary-identity} give
\begin{equation}
 \begin{aligned}
 a J_{(1,0),(s_1,s_2)} &= s_1 F_2 - F_{1,S}(a+b),\\
 b J_{(1,1),(s_1,s_2)} &= s_2 J_{(1,0),(s_1,s_2)} + J^{(1)}_{1,S}(a+b).
 \end{aligned}
 \label{eq:reduction-two-step-example}
\end{equation}
Using $J^{(1)}_{1,S}(a+b) = S F_{1,S}(a+b)/(a+b)$ gives the complete reduction
\begin{equation}
 \boxed{
 J_{(1,1),(s_1,s_2)}(a,b)
 =
 \frac{s_1 s_2}{ab} F_2
 +
 \frac{a s_1 - b s_2}{ab(a+b)} F_{1,S}(a+b).
 }
 \label{eq:reduction-J11-example}
\end{equation}
Setting $\tau_1=u\tau_2$ evaluates the two-time seed explicitly as a Gauss hypergeometric function,
\begin{equation}
 F_2
 =
 \Gamma(S)\int_0^1 \dd u\, u^{s_1-1}(b+au)^{-S}
 =
 \frac{\Gamma(S)}{s_1 b^S}
 \,{}_2F_1\!\left(S,s_1;s_1+1;-\frac{a}{b}\right).
 \label{eq:reduction-F2-Gauss}
\end{equation}

Two subtleties govern how this reduction is used in physical observables. First, regulator limits must be taken only after combining rational coefficients with seeds: for example, $(s)_3 F_{1,s}(a)/a^3 \to 2/a^3$ as $s\to 0$ because a coefficient zero cancels the pole of $F_{1,s}$. Second, a coincident-time face generated by Eq.~\eqref{eq:reduction-boundary-identity} carries integer index $p_1+p_2$, whereas a physical delta-function contact carries index $p_1+p_2-1$ before local vertex powers are included; contact measures are therefore assigned prior to reduction.

\subsection{Two-time Laurent expansion and symbol}

Setting $s_1=s_2=\delta$, $T=a+b$, $\bar{T}=T/\mu_{\rm ref}$, and $\ell_b=\log(b/\mu_{\rm ref})$, the two-time seed differential equation~\eqref{eq:seed-dlog} reads
\begin{equation}
 \dd\mathfrak{F}_{2,(\delta,\delta)}(a,b)
 =
 \Gamma(2\delta)\bar{T}^{-2\delta}\,\dd\log\frac{a}{b}
 - \delta\mathfrak{F}_{2,(\delta,\delta)}(a,b)\,\dd\log(\bar{a}\bar{b}).
 \label{eq:seed-two-time-dlog}
\end{equation}
Using the boundary condition~\eqref{eq:seed-boundary-data} and Eq.~\eqref{eq:reduction-F2-Gauss} gives the Laurent expansion
\begin{equation}
 \begin{aligned}
 \mathfrak{F}_{2,(\delta,\delta)}(a,b)
 ={}&
 \frac{1}{2\delta^2}
 - \frac{\gamma_E + \ell_b}{\delta}
 + f_2(a,b)
 + 2\gamma_E\ell_b + \gamma_E^2 + \zeta_2
 + O(\delta),\\
 f_2(a,b) :={}& \ell_b^2 + \operatorname{Li}_2\!\left(-\frac{a}{b}\right),
 \end{aligned}
 \label{eq:seed-two-time-expansion}
\end{equation}
continued from $a,b>0$. In the four-term endpoint block~\eqref{eq:ordered-triangle-endpoint-block}, all $1/\delta^2$, $1/\delta$, $\gamma_E$, $\zeta_2$, and $\ell_b^2$ terms cancel, leaving the finite dilogarithm combination~\eqref{eq:seed-triangle-finite-block}. Separately, the weight-two part $f_2(a,b)$ obeys
\begin{equation}
 \dd f_2
 =
 (\log\bar{b} - \log\bar{T})\,\dd\log\bar{a}
 + (\log\bar{b} + \log\bar{T})\,\dd\log\bar{b},
 \label{eq:seed-two-time-finite-differential}
\end{equation}
with symbol
\begin{equation}
 \boxed{\displaystyle
 \mathcal{S}[f_2(a,b)]
 =
 \bar{b}\otimes\bar{b}
 + \bar{b}\otimes\bar{a}
 - \bar{T}\otimes\bar{a}
 + \bar{T}\otimes\bar{b}.
 }
 \label{eq:seed-two-time-symbol}
\end{equation}

\section{Supporting calculations for the inflationary letter analysis}

\subsection{Larger spectator cycles}
\label{app:profile-larger-cycles}

The box and pentagon entries in Table~\ref{tab:S-profile-alphabets} follow from the selected letters $L_N$ of Eq.~\eqref{eq:S-cycle-target}. Any image edge either adds $+2q_e$ to an internal rate or reverses one of the signs required by $L_N$, so only the uncut all-direct sector can supply $L_N$. For the labeled cycle $G_*=(1,\ldots,N)$, define
\begin{equation}
 S_j = \sum_{a=2}^{j+1} k_a - q_{\{1\}} - q_{\{1,\ldots,j+1\}},
 \qquad
 q_{\{1,\ldots,N\}} = q_\varnothing.
\end{equation}
The word $[K,L_N,S_{N-2},\ldots,S_1]$ has coefficient $-\ii^N\mathcal{N}_{G_*}(0)\ne 0$ and arises solely from the all-direct ordering $(2,\ldots,N,1)$ of $G_*$. Pairing this branch assignment with its global reversal gives the multiplier $1+(-1)^N\mathrm{e}^{\ii\pi N\alpha}$ in Eq.~\eqref{eq:S-cycle-return}, which equals $2$ at $\alpha=0$ for the box ($N=4$) and has a simple zero for the pentagon ($N=5$).

\subsection{A covariant rolling-spectator background}
\label{app:rolling-background}

With $Z(\phi)=Z_*\mathrm{e}^{b(\phi-\phi_*)/M}$ in Eq.~\eqref{eq:spectator-action} and the exponential inflaton potential
\begin{equation}
 V(\phi)
 =
 \left(3 - \frac{\lambda_\phi^2}{2}\right)
 M^2 H_*^2 \mathrm{e}^{-\lambda_\phi(\phi-\phi_*)/M},
 \label{eq:rolling-spectator-potential}
\end{equation}
the power-law inflationary solution has $\widehat{\tau}=-\eta/t_*$, $a=a_*\widehat{\tau}^{-p}$, $a_* t_* = p/H_*$, and $Z=Z_*\widehat{\tau}^{-\kappa}$, where $p=(1-\lambda_\phi^2/2)^{-1}$ and $\kappa=pb\lambda_\phi$ \cite{Lucchin:1984yf}. At fixed $b\ne 0, H_*, Z_*, g$, we have $p-1=O(\kappa^2)$. To linear order in $\kappa$, the scale factor therefore remains de Sitter while the kinetic coefficient of $\psi$ evolves.

\subsection{Physical distinctness of the restored triangle letters}
\label{app:rolling-kinematics}

To verify that all sixteen letters in Eq.~\eqref{eq:rolling-triangle-letter-classes} remain distinct after imposing momentum conservation, parametrize the momenta by $\mathbf{k}_1=(r_1,0,0)$, $\mathbf{k}_2=(r_2,r_3,0)$, $\mathbf{k}_3=-\mathbf{k}_1-\mathbf{k}_2$, and $\boldsymbol{\ell}=(s_1,s_2,s_3)$, with $y_1=|\boldsymbol{\ell}+\mathbf{k}_1|$, $y_2=|\boldsymbol{\ell}+\mathbf{k}_1+\mathbf{k}_2|$, and $y_3=|\boldsymbol{\ell}|$. The six squared energies $k_i^2$ and $y_i^2$ have Jacobian $-64 r_1^3 r_3^2 s_3$ with respect to $(r_1,r_2,r_3,s_1,s_2,s_3)$. They therefore form independent local coordinates on the physical kinematic patch, so no physical relation identifies any two of the sixteen letters up to a nonzero constant multiple. The nonzero word coefficients in Table~\ref{tab:rolling-triangle-coefficients} thus establish $d_C=1$ for all sixteen letters.

\subsection{Goldstone wavefunction certificate}
\label{app:goldstone-wavefunction-certificate}

The leading folded poles displayed in Eq.~\eqref{eq:G-folded-principal-symbol} can be extracted directly by successive analytic continuations. For $r=1$, continue counterclockwise around $k_1=0$; for $r=2$, continue first around $k_2=0$ and then around $k_1=0$, avoiding all other divisors and subtracting the original value at each step. On each encircled leg, the Bessel connection formula produces a growing mode $(1-k_i t)\mathrm{e}^{k_i t}$ at $h=0$ with coefficient $-\ii\pi h + O(h^2)$. Only the product of the selected growing modes carries total rate $L_R$.

At common large time with fixed time difference, this component integrates to $\Gamma(12+\Lambda_M)L_R^{-12-\Lambda_M}$, where $\Lambda_M = \alpha+\beta_M+7h/2$. A subsequent counterclockwise variation around $L_R=0$ multiplies this by $-2\pi\ii\Lambda_M$ at leading order. Since words at degree $r+1$ have length at most $r+1$, dividing the $r+1$ successive variations by $(2\pi\ii)^{r+1}$ extracts the coefficients in Eq.~\eqref{eq:G-folded-principal-symbol}. Because the exchange-channel residue of $\mathcal{A}_R$ factorizes into the nonzero cubic and quartic on-shell vertices, whereas competing partitions have distinct channel poles and the local contact term is regular on that pole, the bounds $d_W=2$ and $d_W=3$ are saturated in the complete wavefunction.

\section{Detailed finite-parameter proofs}

\subsection{The genus-two bubble period is non-elliptic}
\label{app:bubble-genus-two}

The genus-two curve $V^2 = 1 - 4U^5$ in Eq.~\eqref{eq:bubble-geometries} has a simple Jacobian, so its period does not reduce to elliptic periods. Specifically, the automorphism $U\mapsto \xi_5 U$ embeds the quartic cyclotomic field $\mathbb{Q}(\xi_5)$ into the endomorphism algebra of the Jacobian. If the Jacobian were isogenous to a product of two non-isogenous elliptic curves, its endomorphism algebra would be a product of fields of degree at most two, which cannot contain $\mathbb{Q}(\xi_5)$. If it were isogenous to the square of one elliptic curve, its endomorphism algebra would be $M_2(K)$ with $K=\mathbb{Q}$ or an imaginary quadratic field; since the only quadratic subfield of $\mathbb{Q}(\xi_5)$ is real, the degree-four cyclotomic polynomial remains irreducible over $K$, ruling out an embedding into $M_2(K)$ as well.

\subsection{Nested monodromies for spectator cycles}
\label{app:cycle-monodromy-proof}

We construct the nested monodromy that extracts the closed period~\eqref{eq:cycles-monodromy-certificate} and verify that it leaves all proper-cut functions invariant on physical kinematics.

Hold $a_1^-,\ldots,a_{m-1}^-$ fixed, vary $w=a_m^-$, and define the nested rate sums $z_0=w$ and $z_j = w + \sum_{i=m-j}^{m-1} a_i^-$, so that $z_{m-1}=L^-$. The seed differential equation~\eqref{eq:seed-dlog} couples the integral before and after the $j$-th merger through the one-form $z_{j-1}^{j\alpha-1} z_j^{-(j+1)\alpha}\,\dd w$. Integrating this one-form along the Pochhammer contour (the commutator of continuations around its two branch points) yields a nonzero phase multiplying
\begin{equation}
 (1-\mathrm{e}^{2\pi\ii j\alpha})
 (1-\mathrm{e}^{-2\pi\ii(j+1)\alpha})
 (a_{m-j}^-)^{-\alpha}
 B\!\left(j\alpha,\,1-(j+1)\alpha\right),
 \qquad j=1,\ldots,m-1,
\end{equation}
each factor of which is nonzero for coprime $(r,N)$. After the $j$-th merger, multiplying the seed by $z_j^{(j+1)\alpha}$ makes its differential proportional to the next merged seed via the preceding one-form, terminating at $\Gamma(m\alpha)$. Taking the left-nested commutator of these Pochhammer continuations in increasing $j$ therefore adds the product of the one-form integrals to the path seed while leaving that increment fixed.

Evaluating the product of beta functions gives
\begin{equation}
 \prod_{j=1}^{m-1} B\!\left(j\alpha,\,1-(j+1)\alpha\right)
 =
 \frac{\sin^{m-2}(\pi\alpha)\,\Gamma(\alpha)^{m-1}\Gamma(1-m\alpha)}
 {\prod_{j=2}^{m-1}\sin(\pi j\alpha)\,\Gamma(1-\alpha)}.
\end{equation}
After coordinate rescaling, this gamma ratio is the simplex integral of the Griffiths residue form in Eq.~\eqref{eq:cycles-Fermat-variety}, and the Pochhammer factors close the simplex into a compact cycle. Together with the nonzero prefactors $p_N\mathcal{N}_G$, $\Gamma(\alpha)$, and the variation $(e^{-2\pi\ii\alpha}-1)\lambda_0^{-\alpha}$ around $\lambda_0=0$, the complete wavefunction varies by this nonzero closed period.

No competing term in the wavefunction cancels this variation. All continuations begin at a common base point, preserving relative phases. The negative end signs in $L^-$ forbid any image edge along the path, while the nested divisors $z_0=0,\ldots,z_{m-1}=0$ uniquely determine the vertex ordering and labeled cycle; every competing term misses at least one divisor and has zero variation under the nested commutator.

This separation holds on momentum-conserving physical kinematics. Set $\boldsymbol{\ell}=(0,0,7)$ and $\mathbf{k}_j = s_N\mathbf{v}_j$ for $j\ge 1$, where the $\mathbf{v}_j$ are the first $N-1$ vectors of $(1,0,0)$, $(0,2,0)$, $(0,3,4)$, $(2,-3,6)$, with $\mathbf{k}_0=-\sum_{j\ge 1}\mathbf{k}_j$. For $N=3,4,5$, the values $s_N = 21/2,\, 28/11,\, 5/8$ place the kinematics on $L^-=0$ with all energies and all proper-cut rates strictly nonzero. At fixed $\boldsymbol{\ell}$, the map from $(\mathbf{k}_1,\ldots,\mathbf{k}_{N-1})$ to $(k_0^2,\ldots,k_{N-1}^2,q_1^2,\ldots,q_{N-1}^2)$ has full rank $2N-1$ at these points, so $L^-=0$ can be encircled within physical kinematics while avoiding every proper-cut singularity. Because the final Pochhammer loop ($j=m-1$) encircles $z_{m-1}=L^-=0$ and a commutator $[A,B]$ acts trivially whenever $B$ acts trivially, the nested commutator leaves every correlator solution invariant while shifting the wavefunction by the nonzero period~\eqref{eq:cycles-monodromy-certificate}. Equation~\eqref{eq:exact-monodromy-criterion} therefore proves $I_*\notin\mathscr{P}_C^{\mathrm{alg}}$.

\subsection{Finite-parameter Goldstone details}
\label{app:goldstone-finite-proof}

We collect here the channel decomposition, noncancellation check, proper-cut systems, and differential Galois proof for Section~\ref{sec:exact-goldstone-selection}.

Taking $k_1,\ldots,k_4\to 0$ with $k_5=k\ne 0$ using complex null momenta, each soft mode expands as $f_{-1}(mt)=1+\frac{1}{2}m^2 t^2\log m+\cdots$. The coefficient of $k_1^2 k_2^2 k_4^2\log k_1\log k_2\log k_4$ at zeroth order in $k_3^2$ receives contributions from six partitions and eighteen vertex placements, all expressible through the integrals $\mathcal{B}_{n,m}(k,q)$ of Eq.~\eqref{eq:exact-G-Bnm}. In particular, the $123|45$ partition contributes $-36 k^2 T_{12}\mathcal{B}_{8,2}(k,q_{45})$, where $q_{ab}=|\mathbf{k}_a+\mathbf{k}_b|$ and $T_{12}=q_{45}^2\det(\mathbf{k}_1,\mathbf{k}_2,\mathbf{k}_3)\,\mathbf{k}_3\cdot(\mathbf{k}_1-\mathbf{k}_2)$, while the other partitions yield $\mathcal{B}_{8,2}$ at $q_{15},q_{25}$ and $\mathcal{B}_{2,8}$ with its derivatives at $q_{24},q_{14},q_{12}$. Using the integral representations of $I_0$ and $K_0$ \cite{NISTDLMF1032}, $\mathcal{B}_{n,m}$ embeds directly into the ordered seed family of Section~\ref{sec:interactions-to-symbols},
\begin{equation}
 \begin{aligned}
 \mathcal{B}_{n,m}(k,q)
 &= \frac{1}{\pi}\int_1^\infty\dd\xi\int_1^\infty\dd\zeta
 \int_{-1}^1\frac{\dd v}{\sqrt{(\xi^2-1)(\zeta^2-1)(1-v^2)}}\\
 &\quad\times\Bigl[J_{(n+1,m+1),\mathbf{0}}(-qv,k\xi+q\zeta)
 + J_{(m+1,n+1),\mathbf{0}}(k\xi-qv,q\zeta)\Bigr],
 \end{aligned}
 \label{eq:exact-G-ordered-seeds}
\end{equation}
where temporary twists are taken to zero after applying the boundary recurrences prior to the auxiliary integrations.

To verify that the $123|45$ channel survives in the complete wavefunction, define the resonant homogeneous basis $H(z)=z^{-9/2}\,{}_2F_1(\tfrac{3}{2},\tfrac{3}{2};1;z)$ and $R(z)=z^{-9/2}\,{}_2F_1(\tfrac{3}{2},\tfrac{3}{2};3;1-z)$ of Eq.~\eqref{eq:exact-G-inhomogeneous}. Under counterclockwise continuations $M_0$ around $z=0$ and $M_1$ around $z=1$ \cite{NISTDLMF15},
\begin{equation}
 M_0 H = -H,
 \qquad
 M_0 R = -R + 16\ii H,
 \qquad
 M_1 H = H - \frac{\ii}{4} R,
 \qquad
 M_1 R = R.
 \label{eq:exact-G-resonant-monodromy}
\end{equation}
On the initial sheet, $\mathcal{B}_{8,2}(k,q)$ is holomorphic at $z=1$ because the two terms of Eq.~\eqref{eq:exact-G-B82-decomp} cancel their singularities there. Because $\Upsilon(z)$ is single-valued around $z=0$, writing $\Delta_j = M_j - 1$ gives $\Delta_0\mathcal{B}_{8,2} = -2a H$ (where $a=2^8\Gamma(\tfrac{9}{2})^2\Gamma(\tfrac{3}{2})^2 k^{-12}$) and hence $\Delta_1\Delta_0\mathcal{B}_{8,2} = \frac{\ii}{2}a R \ne 0$. To realize these loops in momentum-conserving kinematics, deform the complex null vectors by setting $\mathbf{k}_1=(1,\ii,0)$, $\mathbf{k}_2=(1,-\ii,0)$, $\mathbf{k}_3=\xi(-3,5\ii,4)$, $\mathbf{k}_4=(1-s^2,\ii(1+s^2),2s)$, and $\mathbf{k}_5=-\sum_{a=1}^4\mathbf{k}_a$ along the smooth curve $(1+\xi)s^2 - 4\xi s + 7\xi - 4 = 0$. Throughout this family, $k_1^2=\cdots=k_4^2=0$, $k^2=-8$, and $q_{45}^2 = 4 - 12\xi$. At $\xi=1$, $s=1+\ii/\sqrt{2}$, we reach the threshold $q_{45}^2=k^2=-8$ with $T_{12}=-640\ii$, while at $\xi=1/3$, $s=(1+\sqrt{6})/2$, we reach $q_{45}^2=0$ with all five other channel invariants ($q_{15}^2,q_{25}^2,q_{24}^2,q_{14}^2,q_{12}^2$) strictly avoiding $0$ and $-8$. Connecting the two points along the curve while avoiding the finitely many singular values of the other channels realizes both $M_0$ and $M_1$. Every other exchange channel stays holomorphic at $q_{45}^2=k^2$ on every continued sheet, and the local contact term involves only Bessel moments of the hard leg with algebraic channel dependence, so $\Delta_1\Delta_0$ annihilates them all and isolates the nonzero $123|45$ channel.

Turning to the proper cuts, since $f_{-1}(mt)=-m\partial_m K_0(mt)$, every cut factor is an energy derivative of the Bessel moment $M_\lambda$ of Eq.~\eqref{eq:exact-G-cut-moment}, with $(n,\lambda)=(4,9)$ for the quartic factor and $(3,3)$ for the cubic factor. Scaling out a reference energy $m_\star$ writes $M_\lambda = m_\star^{-\lambda}\mathscr{F}(\mathbf{x})$ with $x_i=m_i^2/m_\star^2$, where the Bessel differential equations imply $\theta_i^2\mathscr{F} = x_i(\Theta+a)^2\mathscr{F}$ ($\theta_i=x_i\partial_{x_i}$, $\Theta=\sum_i\theta_i$, $a=\lambda/2$), a holonomic system of rank $8$ or $4$ \cite{GotoMatsumoto2017}. Only one cut factor carries the hard leg; setting $m_\star=k$, it depends on $z_B=y_B^2/k^2$ and at most two soft ratios. Near the soft origin, its leading and higher soft coefficients satisfy
\begin{equation}
 \begin{gathered}
 \bigl[\theta_{z_B}^2 - z_B(\theta_{z_B}+a+N)^2\bigr]\mathscr{F}_{\mathbf{0}} = 0,\\
 (n_i+N_i)^2\mathscr{F}_{\mathbf{n}}
 = (\theta_{z_B}+a+N+|\mathbf{n}|-1)^2\mathscr{F}_{\mathbf{n}-\mathbf{e}_i}
 \qquad (n_i>0),
 \end{gathered}
 \label{eq:exact-G-cut-recursion}
\end{equation}
where the commuting residue matrices obey $N_i^2=0$ and $N=\sum_i N_i$. At $N_i=0$ these are homogeneous Legendre elliptic systems, and the nilpotent terms couple finitely many copies of them, exhausting all $8$ and $4$ solutions. The other cut factor contributes only algebraic functions, logarithms, and Mellin constants in the soft expansion.

Let $\mathscr{L}$ be the differential field generated by the fundamental solutions of these soft-coefficient systems over rational functions of the remaining kinematics, together with algebraic prefactors and shared constants. After a finite algebraic cover, the differential Galois group $G$ of $\mathscr{L}$ is connected \cite{vanDerPutSinger2003}. Its reductive quotient is a product of $\mathrm{SL}_2$ factors (up to diagonal identifications across channels). A Levi subgroup lifting this quotient acts semisimply on each self-extension as copies of the standard two-dimensional elliptic representation, so its simultaneous central element $-1$ acts as scalar $-1$ on every elliptic self-extension and as $+1$ on elementary components. Because these scalar actions commute with the unipotent radical, they define a central involution $\iota\in G$. If $\mathscr{L}$ contained a solution of Eq.~\eqref{eq:exact-G-inhomogeneous}, decomposing into $\pm 1$ eigenspaces of $\iota$ would separate the homogeneous elliptic part from the invariant constant source $81/4$ and produce a rational particular solution (and similarly over any finite algebraic extension via the normalized trace), contradicting the nonsplitting proved in Section~\ref{sec:exact-goldstone-selection}.

The simultaneous central element indeed lies in $G$. After the finite cover, each homogeneous Legendre system in a variable $z_B$ has differential Galois group $\mathrm{SL}_2$, since its monodromy group is Zariski dense in $\mathrm{SL}_2$ \cite{vanDerPutSinger2003}. The reductive quotient of $G$ therefore embeds into $\prod_B\mathrm{SL}_2$ and surjects onto every factor. Its Lie algebra is a subalgebra of $\bigoplus_B\mathfrak{sl}_2$ surjecting onto each summand, so by Goursat's lemma for simple Lie algebras it is a direct sum of copies of $\mathfrak{sl}_2$, each embedded diagonally into a subset of the summands through automorphisms of $\mathfrak{sl}_2$. These automorphisms are inner, because the Dynkin diagram $A_1$ has no nontrivial symmetries, and inner automorphisms of $\mathrm{SL}_2$ fix its center. The connected reductive quotient is therefore the image of a product of copies of $\mathrm{SL}_2$ embedded diagonally up to conjugation, and it contains the simultaneous element $(-1,\ldots,-1)$. Lifting this element to a Levi subgroup gives the involution $\iota$ used above.

Finally, for the complete soft coefficient, form tuples of channel solutions sharing the same constant source and quotient by the homogeneous solution spaces of the other channels to recover the nonsplit $45$ system. On any homogeneous $45$ solution $v = c_H H + c_R R$, Eq.~\eqref{eq:exact-G-resonant-monodromy} gives $\Delta_1 v = -\frac{\ii}{4}c_H R$ and $\Delta_1\Delta_0 v = (\frac{\ii}{2}c_H + 4c_R)R$, whose common kernel is zero. Because both $\Delta_1$ and $\Delta_1\Delta_0$ annihilate every other channel and the local term, the homogeneous part of the summation kernel has no $45$ component, so the kernel cannot map onto the constant source without splitting the $45$ system. If the full wavefunction were algebraic over the full proper-cut field $\mathscr{P}_C$, adjoining the independent soft logarithms (fixed by $\iota$) and taking successive Newton--Puiseux expansions would place the selected soft coefficient in an algebraic extension of $\mathscr{L}$, again giving a contradiction. Hence the selected wavefunction contribution lies outside $\mathscr{P}_C^{\mathrm{alg}}$.

\section{Wavefunction witnesses for the seven reflection-cancelled triangle letters}
\label{app:witnesses}

All seven letters in $\mathcal{B}_\triangle$ of Eq.~\eqref{eq:cc-triangle-beyond} occur with nonzero weight-three words in the conformal triangle wavefunction. In the all-direct part $\mathcal{I}_\triangle^{\mathrm{dir}}$ of the wavefunction integral~\eqref{eq:cc-cubic-wave-integral}, with common prefactors suppressed, the following period-free words have nonzero coefficients:
\begin{equation}
 \begin{array}{l|r}
 w & \operatorname{coeff}_w \mathcal{W}^{(3)}(\mathcal{I}_\triangle^{\mathrm{dir}})
 \\ \hline
 {}[K,\,x_3-y_3-y_2,\,x_2-y_1+y_2] & -1\\
 {}[x_3+y_3+y_2,\,x_1+x_2-y_3-y_2,\,x_2-y_1-y_2] & 1\\
 {}[x_2+y_1+y_2,\,x_1+x_3-y_1-y_2,\,x_3-y_3-y_2] & 1\\
 {}[x_3+y_3+y_2,\,x_2+y_1-y_2,\,x_1-y_1-y_3] & -1\\
 {}[x_1+y_1+y_3,\,x_2+x_3-y_1-y_3,\,x_3-y_3-y_2] & 1\\
 {}[x_3+y_3+y_2,\,x_1+y_1-y_3,\,x_2-y_1-y_2] & -1\\
 {}[x_2+y_1+y_2,\,x_1-y_1+y_3,\,x_3-y_3-y_2] & -1
 \end{array}
 \label{eq:conformal-triangle-words}
\end{equation}
These words also appear in the ordinary weight-three symbol and provide explicit wavefunction support for all seven letters that pass CISF yet cancel under time reflection in the conformal correlator.

\bibliographystyle{JHEP}
\bibliography{biblio}

\end{document}